\documentclass[showpacs,amsmath,amssymb,twocolumn,superscriptaddress,notitlepage,preprintnumbers,pra]{revtex4-2}

\usepackage{amsmath,amssymb,amsthm,mathrsfs,amsfonts,dsfont}
\usepackage{subfigure, epsfig}
\usepackage{braket}
\usepackage{bm}
\usepackage{enumerate}
\usepackage{qcircuit}
\usepackage{graphicx}
\usepackage{algorithm}
\usepackage{algpseudocode}
\usepackage[svgnames]{xcolor}
\usepackage{hyperref}
\hypersetup{
     colorlinks = true,
     linkcolor = Maroon,
     anchorcolor = black,
     citecolor = DarkBlue,
     filecolor = blue,
     urlcolor = DarkBlue
     }
\usepackage{comment}
\usepackage[normalem]{ulem}
\usepackage{bbm}

\makeatletter
\newcommand{\runinsection}[1]{%
  \par\refstepcounter{section}
  \def\@currentlabelname{#1}
  \noindent\textbf{\textit{#1}}}
\makeatother

\usepackage{varioref}
\labelformat{equation}{#1}

\labelformat{section}{#1}

\labelformat{figure}{#1}

\labelformat{proposition}{#1}

\labelformat{lemma}{#1}

\labelformat{theorem}{#1}

\labelformat{observation}{#1}

\labelformat{definition}{#1}

\labelformat{problem}{#1}

\labelformat{algorithm}{#1}

\labelformat{corollary}{#1}

\labelformat{statement}{#1}

\labelformat{hypothesis}{#1}

\newtheorem{theorem}{Theorem}

\newtheorem{proposition}{Proposition}

\newtheorem{lemma}{Lemma}

\newtheorem{definition}{Definition}

\begin{document}

\title{Confinement-stabilized heralded quantum memory}

\date{\today}

\author{Shreyas Sadugol}
\affiliation{School of Physical and Chemical Sciences, Queen Mary University of London, London, E1 4NS, United Kingdom}
\affiliation{Massachusetts College of Liberal Arts, North Adams, MA, USA}

\author{Daniel Serrano}
\affiliation{School of Physical and Chemical Sciences, Queen Mary University of London, London, E1 4NS, United Kingdom}

\author{Alexander Yosifov}
\affiliation{Clarendon Laboratory, University of Oxford, Parks Road, Oxford, OX1 3PU, United Kingdom}

\author{Aditya Iyer}
\affiliation{Clarendon Laboratory, University of Oxford, Parks Road, Oxford, OX1 3PU, United Kingdom}

\author{Vlatko Vedral}
\affiliation{Clarendon Laboratory, University of Oxford, Parks Road, Oxford, OX1 3PU, United Kingdom}

\author{Jinzhao Sun}
\email{jinzhao.sun.phys@gmail.com}
\affiliation{School of Physical and Chemical Sciences, Queen Mary University of London, London, E1 4NS, United Kingdom}

\begin{abstract}
Quantum memories in interacting arrays face couplings that stay on during storage and can scramble information even without environmental noise. Code design, however, often assumes an idle Hamiltonian. Here we reverse the design order and build a confinement-stabilized Hamiltonian-aware memory around an always-on long-range Ising interaction, combining its passive dynamical protection with an error-detecting quantum code. We prove that diagonal short-range Hamiltonians cannot supply growing local gaps out of an encoding sector, whereas the long-range interaction can reduce total coherent leakage as more spins are added. In an open chain, the same interaction also confines excitations near the boundaries, without engineered disorder or external fields. We further construct a mirror active-pair code whose checks are conserved by the dynamics, and measure them after storage to flag residual local errors. Code placement becomes a design principle and can change coherent leakage by orders of magnitude even for identical checks and code distances. For a 20-spin chain under local spin-flip and dephasing noise, we reduce undetected logical error by more than 50-fold relative to an unencoded edge qubit, with about 5\% of rounds discarded.
\end{abstract}

\maketitle

\let\oldaddcontentsline\addcontentsline
\renewcommand{\addcontentsline}[3]{}

\section{Introduction}
Reliable storage of quantum information is a prerequisite for scalable quantum technologies. Quantum error correction protects information against local noise and enables fault-tolerant computation~\cite{Shor1995,Knill2005,Terhal2015,sun2026quantum}, while long-lived memories buffer and synchronize entanglement in quantum repeaters~\cite{Briegel1998,Sangouard2011,quantum_repeaters2023}, distributed processors~\cite{Cirac1999,Monroe2014}, and quantum networks~\cite{Kimble2008,Wehner2018}. Yet in platforms based on trapped ions~\cite{blatt2012quantum,Jurcevic2014,Richerme2014,LanyonTrappedIons,Monroe2021,noel2022measurement}, Rydberg atoms~\cite{Bernien2017,Browaeys2020,Bluvstein2022}, dipolar molecules~\cite{Yan2013,Schindewolf2022}, and cavity-mediated systems~\cite{Baumann2010,Landig2016,Vaidya2018,Ritsch2013}, couplings can remain on. Stored information must then resist environmental noise and the array's own coherent dynamics: fields and residual couplings can change excitation number, while hopping moves excitations and spreads information through the device~\cite{Deutsch1991,Srednicki1994,Rigol2008}; static imperfections can further amplify that~\cite{Merrill2025photonic,Lichtman2019rydberg,Warttmann_2026,Keller2025nanofiber}.

While many-body localization~\cite{Nandkishore2015,Abanin2019}, kinetically constrained and scarred dynamics~\cite{Bernien2017,Turner2018}, fractons~\cite{Pretko2020,Nandkishore2019}, and decoherence-free subspaces~\cite{Zanardi1997,Lidar1998,v11LidarBaconWhaley1999} can protect stored information, they all come at a price: localization requires disorder or external fields, constrained dynamics relies on fine-tuning that generic perturbations destroy, and decoherence-free subspaces protect only against noise with a specific symmetry. Meanwhile, quantum error-correcting codes are usually designed for an idle Hamiltonian, where coherent evolution is either absent or compensated for, and residual interactions are treated as errors. Hamiltonian-based methods, in turn, can protect a code, but necessitate either engineered interactions~\cite{Jordan2006,v11MarvianLidar2017,Kitaev2003,Puri2017} or construction from eigenstates of the prescribed physical Hamiltonian~\cite{PICodes,Ouyang2021Ferromagnets} to stabilize a particular encoding; approximate quantum error-correcting codes have also been constructed in this context~\cite{Brandao2019EigenstateQECC}. Still, with fixed, always-on couplings, the Hamiltonian can drive the stored state out of its encoding subspace and cause the code's checks to fail even with no environmental noise. The challenge is hence to keep the encoding stable under the native dynamics while detecting residual errors without revealing the stored information.

Here we reverse the design order and build a confinement-stabilized Hamiltonian-aware memory by adapting the encoding and its physical placement to the native always-on interaction. The Ising interaction provides two forms of confinement without engineered disorder or an external confining field. First, changing excitation number modifies a spin's interaction with the rest of the chain. For certain low-excitation-number quenches, at fixed bare coupling, long-range interactions (i.e., decay exponent $\alpha<1$) produce growing gaps for local transitions between excitation-number sectors. This \emph{sector confinement} can suppress transitions so the total coherent leakage falls as more spins are added. We prove that diagonal Hamiltonians with bounded interaction strength per site have a size-independent bound on local transition energies. Second, within a sector, the same interaction generates a convex potential in an open chain, with steep edge slopes that suppress hopping. This \emph{spatial confinement} is analogous to Stark localization~\cite{Schulz2019Stark,vanNieuwenburg2019Bloch} and complements domain-wall confinement~\cite{Lerose2019PRB,Kormos2017,Mazza2019,Lerose2020,domainWallConfinement_2021,Liu2019}. 
Spatial confinement makes code placement a physical design variable: statically equivalent encodings (with identical checks and code distance) differ in leakage by orders of magnitude because the hopping energies depend on where the other excitations sit. Both forms of confinement hold over a range of exponents and are robust under weak local perturbations and static disorder.

Fixed-excitation sectors protect against collective dephasing~\cite{Zanardi1997,Lidar1998,lidar_concatenating_1998}; nonetheless, local dephasing can still change relative phases within a sector. To that end, we build a mirror active-pair code whose placement exploits the confining energy landscape of the always-on interaction and whose checks are drawn from its symmetries, so that one coupling both suppresses coherent errors and heralds incoherent ones. The code can be connected to the constant-excitation family~\cite{ouyang_avoiding_2020}. In the strong-confinement limit, single-site Pauli errors are flagged or harmless, so leading stochastic silent errors require two errors. Final checks identify rounds to discard without measuring the stored qubit, giving a heralded memory. For a 20-spin chain under independent spin-flip and dephasing noise, we show more than a 50-fold reduction in undetected logical error relative to an unencoded edge qubit, with approximately $5\%$ of rounds discarded.

\section{General framework for a passive memory}\label{sec:framework}
We write $H=H_0+V$, where $H_0$ is the dominant interaction and $V$ collects weaker fields and residual couplings. A passive memory places three requirements on $H_0$.

\textit{Requirement 1: an invariant encoding subspace.}---A conserved quantity $Q$ of $H_0$, $[H_0,Q]=0$, divides the Hilbert space into exactly invariant sectors with projectors $\{P_b\}$. These sectors are the natural encoding subspaces.

\begin{definition}[Body order and range]
\label{def:kbody}
Write $H=\sum_a h_a$. $H$ is $k$-body if each term acts on at most $k$ sites, with $k$ independent of system size $N$. $H$ is short-range if the total strength of the terms acting on each site is bounded by a constant $h$ independent of $N$, i.e., $\sum_{a:\,i\in a}\|h_a\|\le h$ $\forall i$, and long-range otherwise.
\end{definition}

\textit{Requirement 2: robustness to static perturbations.}---The protection must remain effective under $V$, which is fixed by the hardware, not by $Q$. Its sector-changing part $V_\perp=V-\sum_bP_bVP_b$ causes leakage, while its sector-preserving part can still move excitations within a sector. Device errors are well described by low-weight terms: one-body (stray fields, calibration errors) and two-body (crosstalk, residual couplings)~\cite{Sun_2021,Sarovar2020crosstalk,Rudinger2021crosstalkGST,Harper2020noise,vandenBerg2023PEC}. We hence take $V_\perp$ to be $k$-body. For additive $Q=\sum_iq_i$, such a term changes $Q$ by an $N$-independent amount and connects sector $b$ only to $\mathcal O(1)$ nearby sectors. A channel of strength $\lambda$ between eigenstates of $H_0$ with energies $E$ and $E'$ in sectors $b\neq b'$, separated by the sector gap
\begin{equation}
\Delta_{b,b'}\equiv|E-E'|,
\label{eq:gap}
\end{equation}
produces the time-averaged leakage
\begin{equation}
\langle P_{b\to b'}\rangle\simeq2\Big(\frac{\lambda}{\Delta_{b,b'}}\Big)^2.
\label{eq:TLS_leakage}
\end{equation}
To leading order in $\lambda/\Delta_{b,b'}$, channels into orthogonal final states add (SI Sec.~\ref{sec:SectorConfinement_SI}).

\textit{Requirement 3: scalable sector protection.}---The suppression must overcome the increasing number of leakage channels. A perturbation can open $\mathcal O(N)$ such channels as the array grows, so the sector leakage $\langle P^{\rm sector}_{\rm leak}\rangle\sim N(\lambda/\Delta_{b,b'})^2$. Scalable protection requires the leakage to vanish as $N\to\infty$, so $\Delta_{b,b'}$ must grow faster than $N^{1/2}$. This requirement concerns the coherent leakage generated by $H$; incoherent errors grow with the number of physical qubits in any memory and are handled by the encoding (Theorem~\ref{thm:memory_main}).

\begin{proposition}[No-go for scalable short-range sector protection]
\label{prop:longrange_necessary}
Let $H_0$ be diagonal in the computational basis and short-range, and let $V_\perp$ be $k$-body (Definition~\ref{def:kbody}). Then every sector gap [Eq. \eqref{eq:gap}] between configurations coupled by $V_\perp$ satisfies $\Delta_{b,b'}\le2kh$, independent of $N$. Sector gaps that grow with $N$ therefore require $H_0$ to be long-range.
\end{proposition}

Flipping one spin of a diagonal $H_0$ changes only the terms touching it, so it costs at most $2h$; a $k$-body term connects configurations at most $k$ flips apart, which gives the bound (proof in SI Sec.~\ref{sec:proof_prop1}). Each of the $\mathcal O(N)$ channels then leaks at least $2\lambda^2/(4k^2h^2+4\lambda^2)$ [SI Eq.~\eqref{eq:rabi}], so under a short-range $H_0$ coherent sector leakage cannot fall as the memory grows. Growing gaps require the interaction strength per site to grow with $N$.

\section{Always-on long-range Ising model}\label{subsec:minimal_model} 
The long-range Ising interaction is a minimal two-body realization of the three requirements: it conserves excitation number, and its gaps can outgrow the number of leakage channels, keeping the sectors robust to static perturbations as the chain grows. Its symmetries and energy landscape then set how the encoding is built and placed. For concreteness we consider the simplest setting, an open chain of $N$ spin-$1/2$ particles with the additive charge $Q=\sum_i\sigma_i^z\equiv S^z_{\rm tot}$, a long-range Ising interaction $H_0$ whose terms each conserve $Q$, and weak transverse perturbations $V$
\begin{equation}
\begin{aligned}
H_0&=\sum_{i<j}\frac{J_z}{|i-j|^\alpha}\sigma_i^z\sigma_j^z,~
V=B_x\sum_{i=1}^{N}\sigma_i^x
+J_x\sum_{i=1}^{N-1}\sigma_i^x\sigma_{i+1}^x,
\end{aligned}
\label{eq:HAM}
\end{equation}
with $J_z>0$, $\alpha\ge0$. The field $B_x$ flips individual spins, while $J_x$ flips neighboring spins together: depending on their initial occupations, this either moves an excitation or creates or annihilates a pair. These one- and two-body terms highlight the two tasks of the protective interaction: (i) suppress changes in excitation number and (ii) suppress motion within a fixed-number sector. For static variations of the couplings, see SI Sec.~\ref{sec:unitary errors}.

Requirement 1 is supplied by conservation of $Q$. Counting excitations relative to the fully polarized state $\ket{\uparrow\cdots\uparrow}$, each sector $\mathcal H_b$ contains $b$ down spins and has $S^z_{\rm tot}=N-2b$. These sectors are exactly invariant under $H_0$ and provide the manifolds within which we will construct the encoding. Their robustness under $V$ depends on the energy gaps encountered by sector-changing transitions. At $\alpha=0$, every spin interacts equally with every other spin. The collective Ising form of the Lipkin-Meshkov-Glick model~\cite{LMG_1965} gives $H_0=\tfrac{J_z}{2}[(S^z_{\rm tot})^2-N]$ and $E_b=\tfrac{J_z}{2}[(N-2b)^2-N]$. All configurations in a sector are then degenerate. Flipping one spin thus changes its interaction energy with the entire chain, producing an energy gap that grows linearly with $N$ at fixed low $b$. For $\alpha>0$, distance-dependent couplings lift this degeneracy. The energy change associated with a spin flip is nevertheless controlled by the sum of the couplings touching that spin. At fixed low $b$, the relevant gaps obey
\begin{equation}
\begin{aligned}
\Delta_{b,b+1}\big|_{\alpha=0}
&=2J_z|N-2b-1|,\\
\Delta_{b,b\pm1}(N)
&\sim J_zN^{1-\alpha},
\end{aligned}
\label{eq:gap_scaling}
\end{equation}
where $0\le\alpha<1$ (SI Sec.~\ref{sec:SectorConfinement_SI}). For $\alpha>0$, the second line gives the scale of energy differences between configurations connected by a single flip. The summed interaction strength grows only logarithmically at $\alpha=1$ and remains bounded for $\alpha>1$, consistent with Proposition~\ref{prop:longrange_necessary}. This protection uses a fixed bare pairwise coupling $J_z$: applying Kac normalization to the Ising interaction would keep its energy per site finite and remove the growing gaps~\cite{kastner2025longrangesystemsnonextensivityrescaling}.

To expose how the same interaction affects motion within a sector, we describe each down spin as a hard-core excitation, with at most one excitation per site. The spin-$1/2$ Holstein-Primakoff representation~\cite{HolsteinPrimakoff} gives the exact identities $\sigma_i^z=1-2\hat n_i,$ $\sigma_i^x=\hat a_i+\hat a_i^\dagger,$ and $\hat n_i=\hat a_i^\dagger\hat a_i.$ It separates hopping from excitation-number changes
\begin{equation}
\begin{aligned}
H&=T+U+V_\perp+E_{\rm vac},\\
U&=\sum_i V(i)\hat n_i
+\sum_{i<j}W(i,j)\hat n_i\hat n_j,
\end{aligned}
\label{bosonic}
\end{equation}
where $E_{\rm vac}=J_z\sum_{i<j}|i-j|^{-\alpha}$ is a constant, $T=J_x\sum_{i=1}^{N-1}(\hat a_i^\dagger\hat a_{i+1}+{\rm h.c.})$ is the hopping, $V_\perp=B_x\sum_{i=1}^{N}(\hat a_i^\dagger+\hat a_i)
+J_x\sum_{i=1}^{N-1}(\hat a_i^\dagger\hat a_{i+1}^\dagger+{\rm h.c.}),$ are sector-changing terms, and $V(i)=-2J_z\sum_{j\ne i}|i-j|^{-\alpha},$ and $W(i,j)={4J_z}{|i-j|^{-\alpha}}$. Thus $T+U$ is an extended hard-core Bose-Hubbard Hamiltonian with long-range density interactions. This representation is exact, with no low-density approximation (SI Sec.~\ref{HP_Derivation}). For $\alpha>0$, sites near an open boundary and in the bulk sample different coupling sums, generating the position-dependent potential $V(i)$. Together with the excitation interaction $W(i,j)$, this potential sets the energy gaps of individual hops. The same Ising interaction thereby supplies both the sector gaps and the spatial energy landscape needed to identify stable configurations in which to build the memory.

\section{Sector confinement} We quantify sector protection by the population that leaves the initial sector under the Hamiltonian [Eq.~\eqref{bosonic}]. For $|\psi_b\rangle\in\mathcal H_b$, $P_{\rm leak}^{\rm sector}(t) =
\left\|(I-P_b)e^{-iHt}|\psi_b\rangle\right\|^2.$ In the perturbative regime, this population undergoes rapid, small-amplitude oscillations as excitations are created and annihilated off resonance. Collective tunneling to the symmetry-related sector $N-b$ requires a number of spin flips that grows with $N$, so it is exponentially slow and does not affect storage (SI Table~\ref{tab:budget_coherent}). We thereby average over times long compared with the inverse of the smallest gap $\Delta_{b,b'}$ but short compared with this tunneling time.

These sectors satisfy requirements~2 and~3. For $b\ll N/2$ and $\alpha<1$, the gaps grow as $J_zN^{1-\alpha}$ [Eq.~\eqref{eq:gap_scaling}] and keep the sector bands separated. Once these gaps exceed $|J_x|,|B_x|$, each of the $\mathcal O(N)$ channels out of the sector is an off-resonant two-level process [Eq.~\eqref{eq:TLS_leakage}], and summing them gives
\begin{equation}
\langle P_{\rm leak}^{\rm sector}\rangle
=\frac{1}{t_{\rm av}}\int_0^{t_{\rm av}}P_{\rm leak}^{\rm sector}(t)\,dt\sim
\frac{B_x^2+J_x^2}{J_z^2}\,N^{2\alpha-1}
\label{eq:sector_leakage}
\end{equation}
up to prefactors (SI Sec.~\ref{sec:SectorConfinement_SI}). At fixed bare coupling this vanishes as $N\to\infty$ only for $\alpha<1/2$, the regime that satisfies requirement~3. For $\alpha>1$ the bandwidths become comparable to the gaps, the bands overlap, and this estimate no longer applies~\cite{Shreyas_Shaping_causality_2025}. Sector confinement thus suppresses changes in excitation number. Encoding binomial-type codewords across sectors would then already give a code whose leakage is suppressed by the sector gap, paralleling number-state bosonic codes~\cite{Michael2016Binomial,Albert2018ContinuousVariableCodes,PICodes,Encodingqubitinosc} and their spin analogues~\cite{Omanakuttan_2023,Omanakuttan_2026}. Such codes, however, require permutation-symmetric in-sector states, which the hopping $T$ does not preserve, so sector confinement alone does not protect the encoding against sector-preserving dynamics.

\begin{figure*}[ht!]
    \centering

    \includegraphics[width=\linewidth]{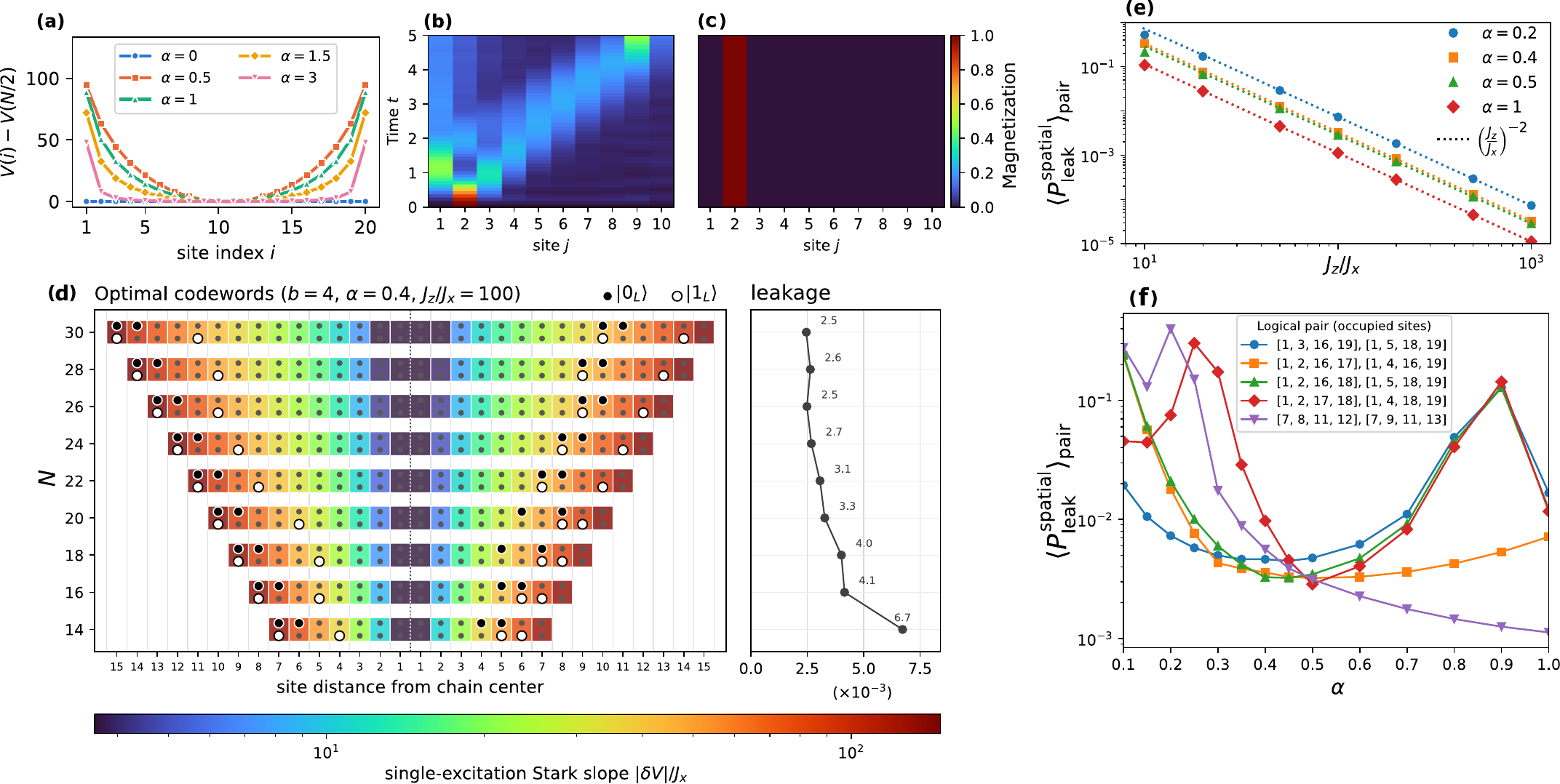}
    \caption{Confinement and code placement under an always-on long-range Ising interaction. (a) Single-excitation potential $V(i)-V(N/2)$ for $N=20$, $J_z/J_x=20$, and $\alpha=0,0.5,1,1.5,3$. The potential is flat at $\alpha=0$ and convex for $\alpha>0$, with the steepest slopes at the edges. Local steps $|\delta V_i|\gtrsim2|J_x|$ suppress hopping; for $b>1$, the hop gaps also include $W$ [Eq.~\eqref{eq:spatial_leak_general}]. (b,c) Normalized local magnetization $[1+\langle\sigma_i^z(t)\rangle]/2$ under Eq.~\eqref{eq:HAM}, starting with one excitation on site $2$, for $N=15$, $\alpha=0.4$, $B_x/J_x=0.1$, and (b)  $J_z/J_x=1$ or (c) $100$. Stronger interactions suppress spreading despite the one- and two-body perturbations. The condition $\alpha<1/2$ concerns decreasing sector leakage with $N$. Boundary-induced spatial confinement requires $\alpha>0$ and sufficiently large hop gaps. (d) Mirror active-pair encodings minimizing intra-sector leakage for $b=4$, $\alpha=0.4$, $J_z/J_x=100$, and even $14\le N\le30$. Left: each chain is centered on its midpoint. Black (white) dots mark occupied sites of $|c_0\rangle$ ($|c_1\rangle$), the displayed branch of $|0_L\rangle$ ($|1_L\rangle$). Colors show $|\delta V|/J_x$, which vanishes at the central bond. Optimal placements occupy edge slopes and leave the center empty. Right: optimal-pair spatial leakage $\langle P_{\rm leak}^{\rm spatial}\rangle_{\rm pair}$ [Eq.~\eqref{eq:L_IPR}], obtained by exact diagonalization of the reflection-even block, approaching a size-independent floor. (e) Optimal-pair leakage versus $J_z/J_x$ for $N=20$, $b=4$, and $\alpha=0.2,0.4,0.5,1$. Markers show exact diagonalization; dotted curves show the two-level hop-channel estimate [Eq.~\eqref{eq:spatial_leak_general}], recovering the $(J_x/J_z)^2$ suppression at strong coupling. For each exponent, the logical pair is the one with the lowest leakage in (f). (f) Leakage versus $\alpha$ for fixed logical pairs, each optimal at some exponent, with $N=20$, $b=4$, and $J_z/J_x=100$ (exact diagonalization). The legend lists the occupied sites of $c_0$ and $c_1$. The strong dependence on $\alpha$, including sharp increases near hop resonances, illustrates the role of the placement.}
    \label{Fig1}
    \end{figure*}

\section{Spatial confinement} When sector leakage is small, the leading dynamics in $\mathcal H_b$ is governed by $H_{\rm eff}^b=T+U$: the diagonal term assigns an energy to each excitation configuration, while $T$ connects configurations through hopping. At $\alpha=0$, $U$ is constant within each sector, leaving free hard-core hopping with dispersion $\omega(k)=2J_x\cos k$ and ballistic transport~\cite{sadugol2026measurement}. Protecting excitation number alone thereby still permits spatial spreading. For $\alpha>0$, the open-chain potential is convex [Fig.~\ref{Fig1}(a)], with neighboring-site energy differences $\delta V_i=V(i+1)-V(i)=-2J_z\left[i^{-\alpha}-(N-i)^{-\alpha}\right].$ Their magnitudes are largest near the boundaries. For a single excitation, $|\delta V_i|\gg|J_x|$ makes adjacent positions strongly off resonance and suppresses hopping, analogously to Stark localization~\cite{Schulz2019Stark,vanNieuwenburg2019Bloch}. The slope is supplied by the interaction geometry, without engineered disorder or an external confining field. Fig.~\ref{Fig1}(b,c) shows the resulting suppression of spreading as $J_z/|J_x|$ increases.

For an excitation initially on edge site $1$, the relevant gap is $|\delta V_1|=2J_z[1-(N-1)^{-\alpha}]$. Its spatial leakage is
\begin{equation}
\langle P_{\rm leak}^{\rm spatial}\rangle_{b=1}
\simeq
2\left(\frac{J_x}{\delta V_1}\right)^2
\xrightarrow{N\to\infty}
\frac12\left(\frac{J_x}{J_z}\right)^2,
\label{eq:edge_leakage}
\end{equation}
at fixed $\alpha>0$ (SI Sec.~\ref{sec:SpatialConfinement_SI}). Spatial leakage falls with $J_z/|J_x|$ but, unlike sector leakage, tends to the $N$-independent value of Eq.~\eqref{eq:edge_leakage} as $N\to\infty$. Periodic boundaries make $V(i)$ uniform and remove this boundary-induced single-excitation confinement mechanism.

With several excitations, the potential slope alone no longer determines whether a hop is suppressed. A hop toward the center lowers the potential $V$, but a hop toward another excitation raises the repulsion $W$. These contributions can cancel, producing a resonant hop even when $J_z\gg|J_x|$. Because both scale with $J_z$, increasing $J_z$ does not remove the cancellation; it must be avoided through the choice of configuration and $\alpha$, using the full hop energies [SI Sec.~\ref{sec:MultiExcitation_SI} and Eq.~\eqref{eq:hop_gap}]. In Fig.~\ref{Fig1}(f), the leakage of a fixed encoding varies by orders of magnitude with $\alpha$ and peaks sharply near resonances. The potential steps that suppress hopping are largest at an intermediate $\alpha$ (SI Sec.~\ref{sec:optimal_alpha}).

\begin{figure*}[ht!]
    \centering

    \includegraphics[width=0.9\linewidth]{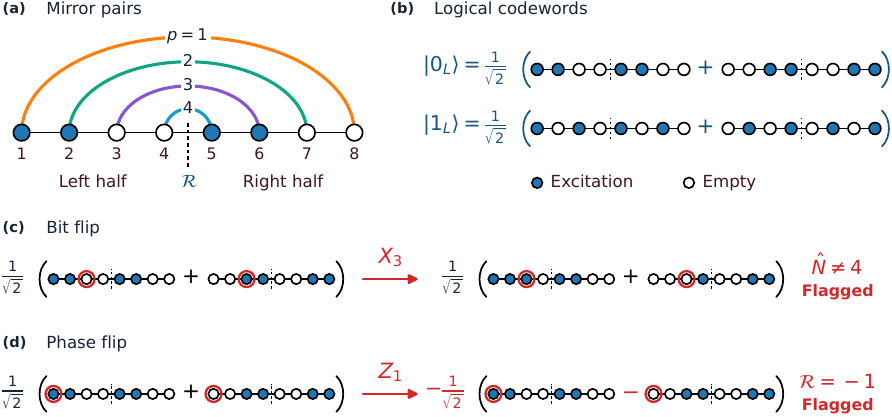}
    \caption{Mirror active-pair code and its error signatures. (a) Colored arcs connect the sites of each active mirror pair in the $N=8$, $K=2$ example. (b) The two logical codewords of Eq.~\eqref{eq:minimal_mirror_code}, each an equal superposition of mirror-related configurations. (c,d) Red rings mark the site acted on in each branch of $|0_L\rangle$. (c) A bit flip $X_3$ creates an excitation in the first branch and removes one from the second, giving five and three excitations, respectively. (d) A phase flip $Z_1$ reverses the relative sign between the branches, giving odd reflection parity.}
    \label{fig:mirror-active-pair-code}
    \end{figure*}

Let $c=(i_1<\cdots<i_b)$ list the occupied sites of a configuration, with energy $E(c)=\langle c|U|c\rangle$. If every hop out of $c$ is off resonance, the leakage is
\begin{equation}
\begin{aligned}
\langle P_{\rm leak}^{\rm spatial}\rangle(c)
&\simeq
2\sum_{c'}
\left(\frac{J_x}{E(c')-E(c)}\right)^2= \Lambda(c;N,\alpha)
\left(\frac{J_x}{J_z}\right)^2.
\end{aligned}
\label{eq:spatial_leak_general}
\end{equation}
The sum runs over configurations one hop away from $c$. Since $V,W\propto J_z$, the dimensionless factor $\Lambda$ depends only on $c$, $N$, and $\alpha$. For the logical pairs of Sec.~\ref{sec:error-detection}, this estimate agrees with exact diagonalization at strong coupling [Fig.~\ref{Fig1}(e)]. This gives a placement rule: choose configurations whose hops all have large energy gaps, including the interactions between excitations. The optimized placements in Fig.~\ref{Fig1}(d) occupy the edge slopes and leave the bulk empty (SI Sec.~\ref{sec:optimal_encoding}). These confined configurations provide the basis for constructing the encoding.

\section{Mirror active-pair code}
\label{sec:error-detection}
Confinement suppresses the coherent errors generated by $H$ but not incoherent ones, such as local spin-flip and dephasing jumps (Sec.~\ref{sec:storage}). These jumps create, remove or dephase excitations but never move them, so the dynamics after a jump remain confined and a static code can detect them.
We therefore encode in occupation patterns that confinement holds in place and take the checks to be conserved quantities of $H_0$, so that every single-site jump either changes a check value, signaling an error, or acts trivially.

For even $N$, pair each site $i$ with its mirror $\bar i=N+1-i$ [Fig.~\ref{fig:mirror-active-pair-code}(a)]. Since $H_0$ is diagonal, it conserves the total number $\hat N=\sum_i\hat n_i$ and the pair totals $t_p=\hat n_{p_L}+\hat n_{p_R}$; we use pair totals rather than single-site occupations because they also commute with reflection. Writing $X_i,Y_i,Z_i$ for the Pauli operators, a single $X_i$ or $Y_i$ changes $\hat N$ and one $t_p$, so it is flagged. A $Z_i$ changes no occupation, so these checks cannot see it. To detect $Z_i$, we must use a third conserved quantity, reflection $\mathcal R$. Superpositions of occupation patterns with unequal energies accumulate relative phases even without noise. To distinguish local dephasing from the coherent evolution using fixed checks, each codeword must be built from equal energy configurations, a degeneracy provided by reflection $E(c)=E(\mathcal R c)$.
Thus the reflection-even superposition $|v_c^+\rangle=
\frac{|c\rangle+|\mathcal R c\rangle}{\sqrt2}$
 retains its internal phase under $H_0$. A $Z_i$ on a site occupied in only one branch flips their relative sign, producing a reflection-odd state. With both logical states reflection-even, this is detected without revealing the stored qubit. Any splitting of the branches by $V$ must stay small on the storage timescale (SI Sec.~\ref{sec:unitary errors}).

To make all the checks compatible with $\mathcal{R}$, the excitations must be balanced over both halves of the chain.
Consequently, we place one excitation in each of a chosen set of $2K$ \emph{active pairs} ($t_p=1$) and leave the rest empty ($t_p=0$). A configuration then only specifies which side of each active pair is occupied, with $K$ excitations on each half. To encode a qubit, two balanced configurations with different energies are utilized; both using the same active pairs, so measuring $t_p$ does not reveal the stored qubit. Moving an excitation to the other side of its pair $X_{p_L}X_{p_R}$ preserves every $t_p$ but produces an imbalance and is detected. For $K=1$, the only balanced configurations are left-right and right-left, which are reflection partners and give a single reflection-even state. For $K=2$, there are three reflection-even states, enough to encode a qubit.

Label a balanced configuration by the set $S$ of active pairs whose left site is occupied. Reflection maps $S$ to its complement $S^c$, so the reflection-even states are $|v_S\rangle=(|S\rangle+|S^c\rangle)/\sqrt2$. With active pairs $1,\dots,4$, we encode
\begin{equation}
|0_L\rangle=|v_{\{1,2\}}\rangle,\qquad |1_L\rangle=|v_{\{1,3\}}\rangle.
\label{eq:minimal_mirror_code}
\end{equation}
Each codeword contains four excitations on eight active sites [Fig.~\ref{fig:mirror-active-pair-code}(b)]. We write $c_0$ and $c_1$ for the configurations $\{1,2\}$ and $\{1,3\}$, and $x=|S\cap S'|$ for the number of active pairs occupied on the left in both codewords ($x=1$ here). Define $\hat s_p=\hat n_{p_R}-\hat n_{p_L}$. The checks $\hat s_1\hat s_4=\hat s_2\hat s_3=-1$ imply balance and exclude the third state, $|v_{\{1,4\}}\rangle$. Together with $t_p$ and $\mathcal R=+1$, they select exactly $\mathcal C_L=\operatorname{span}\{|0_L\rangle,|1_L\rangle\}$. The same construction applies to any set of active pairs, and Eq.~\eqref{eq:minimal_mirror_code} is its smallest instance (details in SI Sec.~\ref{sec:symmetry-construction}).

Every single-site Pauli error is thus detected or, for $Z_i$ on an inactive site, harmless. For $|0_L\rangle$, $X_3$ triggers the excitation-number flag
[Fig.~\ref{fig:mirror-active-pair-code}(c)] and $Z_1$ triggers the
reflection-parity one [Fig.~\ref{fig:mirror-active-pair-code}(d)]. On its eight active sites the code is $[[8,1,2]]$; the empty inactive sites add trivial checks, giving $[[N,1,2]]$ on the full chain. An undetected $X$ error must swap whole active pairs, and a logical flip swaps the two pairs on which the codewords differ ($d_X=4$). A logical phase needs only two $Z$ errors, one on a pair where the codewords differ and one where they agree ($d_Z=2$); there are $16x(K-x)=16$ such patterns (SI Theorem~\ref{thm:z-preserve}; SI Sec.~\ref{sec:stabilizer_subcode}). Flagged single-site jumps and these two-site patterns set $p_{\rm flag}$ and $\varepsilon$ in Theorem~\ref{thm:memory_main}. The code can be rewritten in a dual-rail basis and connected to constant-excitation codes~\cite{ouyang_avoiding_2020}; here, however, the codewords and every check follow from the symmetries of $H_0$. We select its physical placement using the confinement generated by the long-range interaction and analyze terminal
error detection under that storage dynamics. For the general construction from symmetry and the relation to existing codes, see SI Secs.~\ref{sec:symmetry-construction} and~\ref{sec:detailed_comparison}.

\section{Storage round and error analysis}\label{sec:storage}
A storage round prepares an arbitrary state in $\mathcal C_L$, evolves it for a time $\tau$ with the interaction left on, and ends with ideal nondestructive measurements of the code checks: $\hat N$, the pair totals $t_p$, the products $\hat s_1\hat s_4$ and $\hat s_2\hat s_3$, and reflection parity $\mathcal R$. The round is accepted only if all checks return their codespace values; otherwise it is flagged and discarded. We consider independent Markovian local Pauli noise, with jump operators $L_i^\mu=\sqrt{\gamma_\mu}\sigma_i^\mu$ and $\mu\in\{x,y,z\}$~\cite{Bruzewicz_2019}. Each sector is a decoherence-free subspace for collective dephasing, $L_c=\sqrt{\gamma_c}\sum_i\sigma_i^z$, since $\sum_i\sigma_i^z=N-2b$ there [SI Eq.~\eqref{eq:lindblad_full}]. Performance for non-Markovian environments \cite{yosifov2025memory} may be interesting future work. 

The logical states generally have different energies, so a stored superposition precesses at a known frequency, which we remove with a virtual $Z$ rotation at readout (SI Remark~1). We characterize a round by two probabilities: $p_{\rm flag}$ that it is flagged, and $\varepsilon$ that it is accepted but carries a logical error (proof in SI Sec.~\ref{sec:memory_SI}).

\begin{theorem}[Heralded memory under confinement, informal; formal statement in SI Theorem~\ref{thm:memory}]
\label{thm:memory_main}
Let $0<\alpha<1/2$, $J_z\gg|J_x|,|B_x|$, $J_z\tau\gg1$ and $N\gamma_\mu\tau\ll1$, place the codewords on the edge
slopes, away from hop resonances, and track the logical precession. To leading order in $\gamma_\mu\tau$ and
$J_x/J_z$, every single fault is flagged or harmless, and
\begin{equation}
\begin{aligned}
p_{\rm flag}&=\mathcal O\big(N\gamma_\perp\tau\big)+\mathcal O\big(K\gamma_z\tau\big)
+\bar\ell(\tau),\\
\varepsilon&=\mathcal O\big(x(K-x)(\gamma_z\tau)^2\big)+\mathcal O\big(N(\gamma_\perp\tau)^2\big)
+\mathcal O\big(\ell_{\max}^2\big), \nonumber
\end{aligned}
\end{equation}
with $\gamma_\perp=\gamma_x+\gamma_y$ and $\bar\ell(\tau)$ the noiseless leakage of the codewords at the end of the round, whose time average is $P^{\rm spatial}_{\rm leak}+P^{\rm sector}_{\rm leak}$ [Eqs.~\eqref{eq:spatial_leak_general} and \eqref{eq:sector_leakage}]. Collective dephasing causes no error in
the codespace.
\end{theorem}

Theorem~\ref{thm:memory_main} has a simple reading. A single flip changes $\hat N$, and a single $Z$ on an active site makes the codeword reflection odd, so single errors only add to $p_{\rm flag}$. Silent errors need two events. Two $Z$ errors, one on a pair where the codewords differ and one where they agree, keep reflection parity but change the logical phase. A spin flipped and later flipped back restores every occupation, but while it is flipped the Ising interaction gives the two branches of each codeword different phases; since nothing moves, confinement does not suppress this \emph{flip-back} error. Coherent leakage fails the checks and so mainly adds to $p_{\rm flag}$; it enters $\varepsilon$ only at second order, through the difference in how the two codewords return.

For the $N=20$ placement in Fig.~\ref{Fig1}(d), with $\alpha=0.4$, $J_z/J_x=100$, $B_x/J_x=0.1$ and $\gamma_\mu\tau=10^{-3}$, Theorem~\ref{thm:memory_main} gives $\varepsilon\lesssim3.7\times10^{-5}$ and $p_{\rm flag}\simeq0.051$ (SI Sec.~\ref{sec:bare_qubit}). As a baseline, consider an unencoded qubit stored as a single excitation on either edge under the same Hamiltonian. Confinement also suppresses its hopping, but one dephasing error on an edge site is an undetectable logical error, so its silent error is $\varepsilon_B\simeq2\gamma_z\tau=2\times10^{-3}$. The encoding thus lowers the silent error about 54-fold, with only about $5\%$ of rounds discarded. Every spin is exposed to local noise, so the flag rate and the flip-back error grow linearly with $N$, and longer chains need shorter rounds.

\section{Discussion}
Codes are usually designed for an idle Hamiltonian, and an always-on long-range interaction, which spreads information quickly, would seem the worst one to store it under. By reversing the design order, fixing the native interaction first and making the memory Hamiltonian-aware, we have shown that this interaction can itself protect a heralded quantum memory. Three results support this.

First, scalable passive protection requires long-range interactions. No diagonal short-range Hamiltonian can make sector leakage fall as the memory grows (Proposition~\ref{prop:longrange_necessary}), whereas a slowly decaying coupling opens gaps that outgrow the number of leakage channels. The same coupling generates a confining potential in an open chain, so one interaction suppresses both coherent threats to an encoding, changes of excitation number and hopping, without disorder, external fields or fine-tuning, and over a range of exponents rather than at a special point.

Second, placement becomes a design principle alongside code distance. Confinement lets a static code work under always-on dynamics, but its placements are no longer equivalent: encodings with identical checks and distances differ in leakage by orders of magnitude. The best placement is not simply where the potential is steepest, because repulsion between excitations can cancel it and make a hop resonant. Placement must therefore be chosen together with the Hamiltonian.

Third, the code turns silent errors into heralded ones. Even with confinement, a single dephasing event silently corrupts an unencoded qubit. Reflection provides degenerate partners for codeword superpositions, so the mirror active-pair code has phase-sensitive checks conserved by $H_0$; it can be connected to constant-excitation codes~\cite{ouyang_avoiding_2020}, but here every check follows from the Hamiltonian. Every single-site error is then flagged or harmless, and silent errors first appear at second order (Theorem~\ref{thm:memory_main}): more than 50 times below an unencoded edge qubit under the same Hamiltonian at $\gamma_\mu\tau=10^{-3}$, with only about $5\%$ of rounds discarded.  A single native interaction thus both suppresses coherent errors and supplies the checks that herald incoherent ones. Each ingredient is needed: without long-range interactions the sector gaps stay bounded, without open boundaries there is no confining potential, without confinement hopping alone moves the codewords out of $\mathcal C_L$ so the checks fail even without noise, and without the code a single dephasing event is a silent logical error.

Heralded storage of this kind suits entanglement buffering and synchronization in modular and repeater architectures, where flagged rounds are simply retried~\cite{Briegel1998,Sangouard2011}. More broadly, native many-body dynamics can take on part of error suppression and detection: confinement could provide a physical protection layer beneath active error correction, suppressing coherent excursions between checks. Raising the phase-error distance and including noisy checks are natural steps toward codes designed around the Hamiltonians that hardware actually has.

\section*{Data availability} The code used to generate all numerical results and figures is publicly available at \url{https://github.com/Shreyas-phys/Confinement-and-DFS}.

\section*{Acknowledgments} S.S. thanks G.~L.~Celardo, F.~Borgonovi, L.~Kaplan for discussions on long-range interactions in earlier joint work~\cite{Shreyas_Shaping_causality_2025}, which motivated this study. A.Y. and A.I. are supported by UKRI Future Leaders Fellowship (Grant No. 10128920). V.V. thanks the Gordon and Betty Moore Foundation as well as the Conjecture Institute for their financial support.

\bibliographystyle{apsrev4-2}
\bibliography{Ref}


\clearpage

\setcounter{page}{1}

\clearpage
\onecolumngrid
\begin{center}
{\large\textbf{Supplemental Information for\\ [0.30em]
``Confinement-stabilized heralded quantum memory"}}
\end{center}
\vspace{2mm}

\appendix

\counterwithout{equation}{section}
\counterwithout{figure}{section}
\counterwithout{table}{section}

\renewcommand{\thesection}{S\arabic{section}}
\renewcommand{\theequation}{S\arabic{equation}}
\renewcommand{\thefigure}{S\arabic{figure}}
\renewcommand{\thetable}{S\arabic{table}}

\setcounter{equation}{0}
\setcounter{figure}{0}
\setcounter{table}{0}

\renewcommand{\addcontentsline}[3]{\oldaddcontentsline{#1}{#2}{#3}}

\tableofcontents

\section{The storage problem in interacting arrays and our contributions}
\label{sec:contribution_SI}


The leading platforms for quantum memories are interacting spin arrays whose couplings stay on during storage. Stored information is then threatened not only by the environment but also by the array's own coherent dynamics: stray fields and residual couplings leak population out of the encoding subspace, and hopping carries excitations through the array and spreads local information. Even a code that detects every single-site Pauli error can drift out of its accepted subspace under this Hamiltonian, with no noise at all. Protecting such a memory therefore requires more than a good code: the encoding must also be dynamically stable under the storage Hamiltonian.

\subsection{How existing strategies address the problem}

Several established ideas protect quantum information, but each addresses a different part of this problem. \emph{Decoherence-free subspaces} exploit a symmetry of the system-environment coupling, so that the relevant noise cannot distinguish the encoded states~\cite{Zanardi1997,Lidar1998}; their protection is set by that noise algebra and assumes compatible storage dynamics. \emph{Active error correction} uses redundant encoding, syndrome information and recovery to reverse a correctable set of errors~\cite{Shor1995,Terhal2015}. \emph{Concatenation} combines the two, for example a decoherence-free inner encoding with an outer code that handles residual errors~\cite{lidar_concatenating_1998}, and constant-excitation codes built from dual rails form a closely related family~\cite{ouyang_avoiding_2020}. \emph{Hamiltonian error suppression} supplies a complementary physical mechanism, with energy penalties that suppress unwanted transitions, including in two-body constructions~\cite{v11MarvianLidar2017}.

A second line of work protects information through the dynamics itself, by suppressing transport. Many-body localization~\cite{Nandkishore2015,Abanin2019}, kinetically constrained and scarred dynamics~\cite{Bernien2017,Turner2018}, fractons~\cite{Pretko2020,Nandkishore2019}, Stark localization~\cite{Schulz2019Stark,vanNieuwenburg2019Bloch}, and cooperative shielding in long-range systems~\cite{Santos2016,Celardo_2016,AusilioMemory,Shreyas_Shaping_causality_2025} all keep local information from spreading, and many of these works suggest quantum memory as an application. Interaction-induced excitation trapping has been observed in
open long-range spin chains~\cite{Neyenhuis2017Prethermalization},
and prethermal strong zero modes can protect encoded quantum
information~\cite{Else2017Prethermal}. These works generally stop short of guaranteeing a memory or providing a protocol when (local) noise is present: an encoding, checks that detect the errors the dynamics cannot suppress, and an error budget for a storage round. Most also come at a price: localization requires disorder or external fields, and constrained dynamics relies on fine-tuning that generic perturbations destroy.

\subsection{What the single long-range coupling adds}
\emph{Coherent leakage and transport are both suppressed.} The coupling conserves the excitation number, so leaving a sector costs a gap energy (sector confinement). Within a sector, the same coupling generates its own confining potential, which suppresses hopping and holds excitations at the edges of an open chain (spatial confinement). One interaction thus suppresses both coherent motions that threaten an encoding: spin flips and pair creation by the first mechanism, hopping by the second.

\emph{Sector protection improves with system size.} No diagonal short-range Hamiltonian can make sector confinement improve as the memory grows: its sector gaps stay bounded while the number of leakage channels grows with the chain (Proposition~\ref{prop:longrange_necessary}). A long-range coupling removes this bound, and for $\alpha<1/2$ the coherent leakage out of a sector falls as $N^{2\alpha-1}$.

\emph{The protection is robust.} It holds under generic local one- and two-body perturbations, such as stray fields and short-range residual couplings, and over a range of interaction exponents rather than at a special point. Static disorder deforms the confining potential but does not remove it (Sec.~\ref{sec:unitary errors}).

All three properties come from the interaction itself, so the protection needs no engineered disorder, external field or fine-tuning, and the always-on interaction, usually a liability during storage, becomes a passive protection mechanism.

\subsection{From confinement to a working memory}

Confinement alone is not yet a memory. Incoherent noise from the environment poses a different challenge: a Hamiltonian can restrict where an error spreads, but not whether it occurs, and even with confinement, local dephasing silently corrupts an unencoded qubit. We therefore fix the Hamiltonian first, for the properties above, and design the code around it. The checks of the mirror active-pair code are conserved quantities of the same Ising interaction, so the coupling that suppresses coherent errors also heralds incoherent ones: every single local error is flagged or harmless, and silent errors first appear at second order. Although we constructed the code independently, from these symmetries, it can be connected to the constant-excitation family (Sec.~\ref{sec:detailed_comparison}). The code must also sit where confinement protects it. Moving a statically equivalent code within the array leaves its distance and checks unchanged but changes its escape channels, and placements with identical static properties differ in leakage by orders of magnitude. Placement therefore joins distance as a design criterion. The result is a passively stabilized, heralded memory whose usefulness is set by both its acceptance probability and its accepted-state fidelity; its checks still require measurement resources.

\subsection{Scope}

For many-body physics, the construction turns long-range interactions, usually studied as a source of fast or anomalous dynamics, into a working quantum memory rather than a suggested one. For quantum error correction, it asks how a code should be designed when the hardware Hamiltonian stays on during storage, and connects this question to decoherence-free subspaces and Hamiltonian error suppression. More broadly, it shows that native many-body dynamics can take over part of the work of error suppression and detection, which suggests designing codes around the Hamiltonians that quantum hardware actually has.

\section{Symmetry-based construction of the mirror active-pair code}
\label{sec:symmetry-construction}
Confinement suppresses the coherent errors generated by $H$, namely leakage between sectors [Eq.~\eqref{eq:sector_leakage}] and hopping within them [Eq.~\eqref{eq:edge_leakage}], but not incoherent ones. We couple each site to a Markovian environment
\begin{equation}
\dot\rho=-i[H,\rho]+\mathcal D[L_c]\rho+\sum_{i,\mu}\mathcal D[L_i^\mu]\rho,
\label{eq:lindblad_round}
\end{equation}
with $\mu\in\{x,y,z\}$ and $\mathcal D[L]\rho=L\rho L^\dagger-\tfrac12\{L^\dagger L,\rho\}$, with local noise $L_i^\mu=\sqrt{\gamma_\mu}\,\sigma_i^\mu$, and collective dephasing $L_c=\sqrt{\gamma_c}\sum_i\sigma_i^z$. Because $L_i^{\mu\dagger}L_i^\mu\propto\mathbb I$, jumps create, annihilate or dephase excitations but never move them, so transport is still generated by $H$ alone and remains confined. Confinement thus bounds where a jump's effect spreads, though not whether it occurs, and lets a static code suffice. Each sector is a decoherence-free subspace for collective dephasing but not for local $\sigma_i^z$, so the code must ensure that every single-site jump either changes a conserved quantity of $H_0$ or acts trivially.

For even $N$, we pair each site $i$ with its mirror $\bar{i}=N+1-i$, giving $N/2$
mirror pairs $p=(p_{L},p_{R})$ across the left $L$ and right $R$ halves. In
addition to the total excitation number $\hat{N} = \sum_{i} \hat{n}_{i}$, $H_{0}$ commutes with
reflection parity $\mathcal{R}$, $\mathcal{R}\sigma_{i}^{\mu}\mathcal{R} = \sigma_{\bar{i}}^{\mu}$; with the pair totals $t_{p} = \hat{n}_{p_{L}} + \hat{n}_{p_{R}}$; and the left-right imbalance $\hat{M}=\sum_{p}\hat{s}_{p}$,
where $\hat{s}_{p}=\hat{n}_{p_{R}}-\hat{n}_{p_{L}}$. The $t_{p}$ commute mutually and with $\mathcal{R}$, while $\mathcal{R}\hat{M}\mathcal{R}=-\hat{M}$, so only the $M=0$ subspace is compatible with $\mathcal{R}$. We thus define the codespace from the symmetry constraints as
\begin{equation}
\mathcal C=\{|\psi\rangle:\ \hat N=b,\ M=0,\ \mathcal R=+1,\ t_p=t_p^{(0)}\ \forall p\},
\end{equation}
with $t_{p}^{(0)}\in\{0,1\}$. Since doubly occupied pairs push the code to higher $b$
where sectors leak more the case $t_{p}^{(0)}=2$ is omitted, albeit it behaves similarly to pairs with a nil pair total. The $b\leq N/2$ pairs with $t_{p}^{(0)}=1$ form the \textit{active set} $A$, and $M=0$ requires exactly $K=b/2$ of them to have their left
site occupied, so a configuration in $\mathcal{C}$ is defined as a $K$-subset $S\subseteq A$ of active pairs occupied on the left side of a chain.
Since $\mathcal{R}$ maps $S$ to its complement $S^{c}=A\setminus S$, $\mathcal{C}$ is spanned by reflection even states of $K$-configurations
\begin{equation}
    |v_{S}\rangle = \tfrac{1}{\sqrt{2}}(|S\rangle + |S^{c}\rangle),
\end{equation}
with $\dim\mathcal{C}=\tfrac{1}{2}\binom{b}{b/2}$. We encode $|0_{L}\rangle=|v_{S}\rangle$
and $|1_{L}\rangle=|v_{S'}\rangle$ and require that $S'\notin\{S,S^c\}$ so that both codewords are independent, which entails $b\geq 4$.

A single $X_{i}$ error changes the excitation sector of the code, and is detected by the excitation-number $\hat{N}$ and pair-total checks $t_{p}$. A higher weight $X$ error evades the $t_{p}$ checks if 
its support consists of whole active pairs: toggling both sites leaves $t_{p}^{(0)}=1$
invariant but maps $t_{p}^{(0)}=0\leftrightarrow 2$. The undetected $X$-type errors are therefore reflection-symmetric
$F_{U} = \prod_{p\in U} X_{p_{L}}X_{p_{R}}$ with $U\subseteq A$.
They swap the occupation within its pairs, $F_{U}|v_{S}\rangle = |v_{S\triangle U}\rangle$, preserve $M$ iff $|S\triangle U|=K$, act as logical bit flip iff
$S\triangle U \in \{S',S'^{c}\}$, or result in codeword leakage iff
$S\triangle U$ is an unused codeword in $\mathcal{C}$. The minimum size of $U$
for the latter to occur is 2, substituting an active pair for another. Yet for the chosen storage qubit $d_{X}=4\min(x,K-x)$, where $x=|S\cap S'|$ (see Sec.~\ref{sec:stabilizer_subcode}).

Since $Z_{i}=1-2\hat{n}_{i}$ commutes with every $\hat{n}_j$, any $Z$-type error preserves $\hat{N}, \hat{M}$, and the $t_{p}$ but not $\mathcal{R}$. A local $Z$ error thus changes the stored phase while leaving every excitation in place, making the occupation checks insensitive to it. Pair totals dictate how dephasing acts within $\mathcal{C}$ on each mirror pair: $Z$ errors act as the identity on inactive pairs, whereas on active pairs they yield a $-1$ sign on the occupied site and $+1$ on its mirror unoccupied counterpart. A single $Z$ on an active pair thus gives opposite signs to the two mirror components of each codeword and takes it from the even to the odd reflection sector. Meanwhile, reflection reverses each pair imbalance, $\mathcal{R}\hat{s}_{p}\mathcal{R}=-\hat{s}_{p}$.
\begin{lemma}\label{lemma:z-action}
In $\mathcal{C}$, $Z_{i}=+1$ for $i$ in an inactive pair, while for active pairs
$Z_{p_L} = \hat{s}_p$ and $Z_{p_R} = -\hat{s}_p$.
\end{lemma}
\begin{proof}
$Z_{i}=(-1)^{\hat{n}_{i}}$. On an active pair $t_p^{(0)}=1$, so
$\hat{s}_p=1-2\hat{n}_{p_{L}}=Z_{p_{L}}$, while $Z_{p_{R}}=1-2(1-\hat{n}_{p_{L}})=-\hat{s}_{p}$.
\end{proof}

For a general dephasing error, inactive sites and doubly hit active pairs contribute an overall reflection-even sign, while each active pair struck at a single site flips the reflection parity. Necessarily reflection flags the error iff an odd number of active pairs are hit on a single site. A weight-2 $Z$ error on distinct active pairs $p\neq q$ acts as $\pm \hat{s}_{p}\hat{s}_{q}$, which is invariant under $\mathcal{R}$ as both factors change sign. On active pairs in $S\triangle S'$ the branches $|S\rangle$ and $|S'\rangle$ occupy opposite sides so $\hat{s}_{p}$ takes opposite signs on both. As for the remaining active pairs, both pair imbalances take the same sign.

Therefore, a $Z$ error evades detection iff it hits an even number of active pairs on a single site. It then acts as a logical $Z$ iff an odd number of its singly hit active pairs take opposite signs in $\hat{s}_{p}$ for both $S,S'$ (active pairs in $S\triangle S'$). This can be analytically stated and shown as follows:

\begin{theorem}
\label{thm:z-preserve}
    Let $E_{Z}=\prod_{i\in\mathcal{B}}Z_{i}$, and let
    $\Omega\subseteq A$ be the active pairs acted on at exactly one site. Then $E_{Z}$ preserves $\mathcal{C}$ iff $|\Omega|$ is even. In that case, $E_{Z}$ acts as a logical $Z$ iff $|\Omega\cap(S\triangle S')|$ is odd.
\end{theorem}
\begin{proof}
    By Lemma \ref{lemma:z-action}, on $\mathcal{C}$ we have
    $E_{Z}=\prod_{p\in A}(-1)^{\epsilon_{p}^{R}}\hat{s}_{p}^{\epsilon_{p}^{L}+\epsilon_{p}^{R}}$
    where for each pair $\epsilon_{p}^{L},\epsilon_{p}^{R}\in\{0,1\}$ indicate whether $Z$ acts on $p_{L}$ and $p_{R}$ respectively.
    $\mathcal{R}E_{Z}\mathcal{R} = \prod_{p\in A}(-1)^{\epsilon_{p}^{L}}\hat{s}_{p}^{\epsilon_{p}^{L}+\epsilon_{p}^{R}}$.
    Thus, $\mathcal{C}$ is preserved iff $\prod_{p\in A} (-1)^{\epsilon_{p}^{R}-\epsilon_{p}^{L}}=1$, which has non trivial solution when
    $\epsilon_{p}^{L}+\epsilon_{p}^{R}=1$. That is, when $E_{Z}$ acts on only one site of the pair, or equivalently $p\in \Omega$, so the condition becomes $(-1)^{|\Omega|}=1$. Now suppose $|\Omega|$ is even, so
    $E_{Z}=\pm\prod_{p\in \Omega}\hat{s}_{p}$ commutes with
    $\mathcal{R}$. The logical states $|v_{S}\rangle$ and $|v_{S'}\rangle$ are eigenstates of $E_{Z}$ with the same eigenvalues as $|S\rangle$ and $|S'\rangle$, respectively. Additionally, since $\hat{s}_{p}$ flips sign between $|S\rangle$ and
    $|S'\rangle$ iff $p\in S\triangle S'$, the eigenvalues differ by $(-1)^{|\Omega\cap (S\triangle S')|}$. Consequently $E_{Z}$ acts as a logical $Z$ iff $|\Omega\cap (S\triangle S')|$ is odd.
\end{proof}

For this reason the smallest-weight undetected logical $Z$ error is one that has support on an active pair in $S\triangle S'$ and on an active pair outside of it; $d_{Z}=2$. The number of distinct two-site errors that produce a silent logical $Z$ is $16x(K-x)$.
This determines how local dephasing enters the storage error budget. In the strongly confined limit, a single \(Z\) kick on any of the \(4K\) active sites is flagged, whereas the leading undetected phase errors are the two-site events counted above. These are the local-dephasing terms in Theorem~\ref{thm:memory} (Sec.~\ref{sec:memory_SI}).

\section{Comparison with other error correction schemes}
\label{sec:detailed_comparison}

Algebraically the mirror active-pair code is a constant-excitation code, arising from symmetrization of a dual-rail concatenation and projection onto a one-qubit 
stabilizer subcode; physically the same subcode is embedded into an open long-range Ising chain, in such a way that the storage Hamiltonian 
supplies the necessary symmetries and suppresses coherent motion out of the selected code. The algebraic construction of the code fixes the static 
error-detection properties, while the physical embedding controls how well those properties are retained during storage.

\subsection{Dual-rail representation of the parent code}
For an active pair $p=(p_L,p_R)$, let us define the inner encoding
\begin{equation}
    \phi_p:|0\rangle\mapsto|01\rangle_{p_Lp_R},\qquad
    \phi_p:|1\rangle\mapsto|10\rangle_{p_Lp_R},
\end{equation}
where the bit value $a_p=1$ is defined to correspond with left occupation of the pair and right for $a_p=0$. The stabilizer and logical representatives of the dual-rail code are
\begin{equation}
    g_p=-Z_{p_L}Z_{p_R},\qquad
    \mathcal{X}_p=X_{p_L}X_{p_R},\qquad
    \mathcal{Z}_p=Z_{p_L}.
\end{equation}
On the active-pair subspace, we have $\mathcal{Z}_p=\hat{s}_p$ and physical reflection corresponds to the operator
$\mathcal{R}=\prod_{p\in A}\mathcal{X}_p$; as discussed before the two rails of a dual-rail code need not be co-located in space but can be separated by 
the entire array. Let $b=2K$ be the number of active pairs, and let
$\Phi_b=\bigotimes_{p\in A}\phi_p$ be the joint inner encoding. Let $|a|$ denote the Hamming weight of an outer bit string
$a=(a_1,\ldots,a_b)$ and $a^c$ denote its bitwise complement (equivalently, the set of left-occupied active pairs
$S(a)=\{p:a_p=1\}$ is a configuration $S$ as in Sec.~\ref{sec:symmetry-construction}). With every inactive pair fixed in its empty configuration
\begin{align}
    \hat{N}\Phi_b(|a\rangle)&=b\,\Phi_b(|a\rangle),\\
    \hat{M}\Phi_b(|a\rangle)&=(b-2|a|)\,\Phi_b(|a\rangle),\\
    \mathcal{R}\Phi_b(|a\rangle)&=\Phi_b(|a^c\rangle).
\end{align}
The inner stabilizers enforce one excitation per active pair and hence fix $\hat{N}=b$. The outer fixed-weight condition $|a|=K$ enforces the
left-right excitation imbalance $\hat{M}=\sum_{p}\hat{s}_{p}$ to
$M=0$, 
while reflection symmetry pairs each outer configuration with its complement. The reflection-even parent space $\mathcal{C}_{\rm parent}$ is thus 
spanned by
\begin{equation}
    |v_a\rangle=\frac{\Phi_b(|a\rangle)+\Phi_b(|a^c\rangle)}{\sqrt2},
    \qquad |a|=K,
\end{equation}
where $|v_a\rangle=|v_{a^c}\rangle$, and so has dimension
$\tfrac12\binom{b}{b/2}$ as before. Note that this parent space is not, in general, a qubit stabilizer code (for $b=4$ it has dimension three), but it does 
contain one-qubit stabilizer subcodes, including the code we choose for storage.

\subsection{The stored qubit as a stabilizer subcode}\label{sec:stabilizer_subcode}
In the storage protocol, we select a two-dimensional subspace $\mathcal C_L$ of the parent space using two inequivalent configurations $S$, $S'$ as 
logical states. In the dual-rail formulation this means choosing a one-qubit stabilizer subcode
\begin{equation}
    \mathcal C_L=\operatorname{span}\{|v_a\rangle, |v_{a'}\rangle\},
    \qquad a'\notin\{a,a^c\},
\end{equation}
where $|0_L\rangle=|v_a\rangle$ and $|1_L\rangle=|v_{a'}\rangle$.
To elucidate the stabilizer structure of this code, let us define the set $D$ of pairs on which the two configurations differ, i.e.,
$D=\{p:a_p\neq a'_p\}$. Since the two configurations have equal weight and are neither identical nor complementary, both $D$ and $A\setminus D$ are 
nonempty. Moreover, $|D|=2(K-x)$ and $|A\setminus D|=2x$, where we have defined $x=|S\cap S'|$.
If we apply an operator $\mathcal Z_p$ to $|v_a\rangle$, then we pick up a phase of $(-1)^{a_p}$ on the branch labeled by $|a\rangle$ so that a single $
\mathcal{Z}_{p}$ does not stabilize $|v_{a}\rangle$. However, if two pairs $p$, $q$ both lie in $D$, or both lie in $A\setminus D$, their bit-sum parity is 
invariant under complementation and the same between the two configurations
\begin{equation}
    \eta_{pq}=(-1)^{a_p+a_q}=(-1)^{a'_p+a'_q},
\end{equation}
so that $\eta_{pq}\mathcal Z_p\mathcal Z_q$ is a $+1$ stabilizer of $\mathcal C_L$. Taking independent products of these within $D$ and $A\setminus 
D$, we obtain $(|D|-1)+(|A\setminus D|-1)=b-2$ diagonal generators for the outer code, which supplemented by the reflection generator $\prod_{p\in A}
\mathcal X_p$ yield $b-1$ total generators. The distance of the outer code is two: a weight-one outer $\mathcal{X}$ on any rail will change the outer Hamming weight and is thus detected by the fixed-weight 
condition; a weight-one $\mathcal{Z}$ on any rail anticommutes with the reflection stabilizer; a weight-one $\mathcal{Y}$ is detected through the same mechanisms.
By contrast, $\mathcal Z_p\mathcal Z_q$ with $p\in D$ and $q\in A\setminus D$ preserves $\mathcal C_L$ but has opposite eigenvalues on its two 
logical states, and is therefore a weight-two logical $Z$.
For logical bit flips, $\mathcal X_D=\prod_{p\in D}\mathcal X_p$ maps $a\leftrightarrow a'$ and $a^c\leftrightarrow a'^c$, while $\mathcal X_{A\setminus 
D}$ maps $a$ to $a'^c$. These two representatives, related by the reflection stabilizer, have outer weights $|D|=2(K-x)$ and $|A\setminus D|=2x$, 
respectively. Thus the outer code has parameters $[[b,1,2]]$.

Concatenation with the $b$ dual rails affects the physical $X$ and $Z$ weights differently. Each $\mathcal X_p=X_{p_L}X_{p_R}$ has physical weight 
two, so the logical-$X$ representatives above have physical weights $2|D|=4(K-x)$ and $2|A\setminus D|=4x$. More generally, an $X$-type operator that 
keeps $|v_{S}\rangle$ in the parent space has the form $F_U=\prod_{p\in U}X_{p_L}X_{p_R}$, with $U\subseteq A$ and $|S\triangle U|=K$, sending $|v_S\rangle$ to $|v_{S\triangle U}\rangle$. If $S\triangle U$ is 
an unused parent configuration, this process produces leakage out of $\mathcal C_L$; the additional product stabilizers of the selected subcode flag that 
leakage. The operator implements a logical bit flip on $\mathcal C_L$ only when $S\triangle U\in\{S',S'^c\}$, namely for $U=D$ or $U=A\setminus D$. 
Consequently, the selected subcode has
\begin{equation}
    d_X^{(L)}=4\min(x,K-x)\geq4,\qquad d_Z^{(L)}=2,
\end{equation}
where $d_Z^{(L)}$ remains two because each $\mathcal Z_p=Z_{p_L}$ has physical weight one.
This subcode distance must be distinguished from that of the full parent code. A weight-four operator $F_U$ with $|U|=2$ can connect distinct valid parent 
codewords, giving $d_X^{(\mathrm{parent})}=4$. When it instead connects a selected codeword to an unused parent codeword, it is flagged leakage 
rather than a logical error of $\mathcal C_L$. For the minimal code, $b=4$, $K=2$, and $x=1$, so the parent and selected-code $X$ distances both 
happen to be four, and the selected active-site code is $[[8,1,2]]$. Increasing $b$ need not increase $d_X^{(L)}$: it increases only if $\min(x,K-x)$ 
increases. In all cases the overall distance remains two because $d_Z^{(L)}=2$, so the selected active-site subcode has parameters $[[2b,1,2]]$. Embedding this active-site code in the full $N$-qubit chain requires setting every other site to the vacuum state, thus fixing inactive pairs in their empty 
configurations, which adds $N-2b$ Pauli stabilizers, one $Z_{i}$
for each inactive site.
Thus the stabilizer checks also detect errors on the inactive sites: a single $X_i$ or $Y_i$ kick on an inactive site $i$ anticommutes with $Z_{i}$ (or equivalently would cause excitation number and pair-total $t_{p}
$ fluctuation) and is detected, whereas a $Z$ kick acts trivially on an empty site.

\subsection{Constant-excitation concatenation versus dynamical protection}
In~\cite{ouyang_avoiding_2020} constant-excitation codes are constructed by replacing the qubits of an outer stabilizer code with dual rails. The active-site 
code derived above is a member of this general concatenated family; its static equivalence alone does not capture the distinction made in the 
present work. Here a reflection-even parent space is constructed first and the logical pair and its physical placement are then chosen together with the 
storage Hamiltonian. This distinction is pivotal to our approach because relocating an otherwise-equivalent static code leaves the algebraic checks and 
distance unchanged but alters the configuration energies and transition gaps. Sector confinement suppresses coherent processes that change $b$ 
[Eq.~\eqref{eq:sector_leakage}]. Spatial confinement suppresses excitation-conserving hops through the configuration-dependent gaps of 
Eq.~\eqref{eq:hop_gap}, with the corresponding leakage given by Eq.~\eqref{eq:spatial_leak_general}. Mirror embedding keeps $|S\rangle$ and $|
S^c\rangle$ degenerate under $H_0$ and makes reflection a conserved check. Encoding selection must additionally avoid resonant hops and 
unsuppressed virtual mixing between the two logical states. The same abstract code placed at different sites in the array need not inherit these 
protections. Confinement thus supplies a dynamical criterion for choosing among statically equivalent encodings, rather than a blunt approach to concatenation.

\subsection{Relation to decoherence-free, Hamiltonian-suppression, and active schemes}
The fixed-excitation sector is a decoherence-free subspace for the stated collective-dephasing channel~\cite{lidar_concatenating_1998}. On that sector, 
$\sum_iZ_i=N-2b$ is a scalar, so the collective jump operator acts trivially and its dissipator vanishes. This protection is exact for collective dephasing 
within the sector, but it does not cover independent local dephasing. For kicks acting directly on the codespace, a single $Z$ on an active site is flagged 
by reflection, a $Z$ on an inactive site is harmless, and two active-site $Z$ kicks, one on a pair in $D$ and one on a pair in $A\setminus D$, produce 
an undetected logical $Z$.

The two confinement mechanisms address coherent processes outside the decoherence-free subspace. Under $H_0$, the excitation sector is exactly 
invariant; under the full $H$, sector-changing terms remain but their leakage is suppressed. Hopping presents a separate problem because it preserves 
the collective-dephasing-free sector while potentially moving the state out of $\mathcal C_L$. Spatial confinement suppresses these hops. As in other 
energy-penalty approaches to Hamiltonian error suppression~\cite{v11MarvianLidar2017}, the protection acts on coherent transition amplitudes. It does 
not reduce the externally specified local jump rates $\gamma_\mu$, whose effects must still be classified by the checks and the storage error budget. Finally, the mirror active-pair code should not be mistaken for conventional active quantum error correction~\cite{Shor1995,Terhal2015}. Its distance-two 
encoding detects but does not correct a general single-site Pauli error, and the stated protocol contains no recovery operation. Confinement reduces 
coherent excursions between checks, while the encoding and measurements herald the leading local errors. Failed rounds can be discarded or retried, 
and treated as erasures by an outer protocol, but they are not automatically located physical erasures within this code. The result is Hamiltonian-stabilized,
heralded storage, requiring state preparation, end-of-round checks, acceptance postselection, and tracking of the intended logical phase.

\section{Proof of Proposition~\ref{prop:longrange_necessary}}
\label{sec:proof_prop1}
We use Definition~\ref{def:kbody} of the main text.
Body order and range are independent: a $2$-body Hamiltonian may be short- or long-range.

\noindent\textbf{Proposition~\ref{prop:longrange_necessary} (No diagonal short-range Hamiltonian has growing sector gaps).}\ \textit{Let $H_0$ be diagonal in the computational basis and short-range, and let $V_\perp$ be $k$-body (Definition~\ref{def:kbody}). Then every gap $\Delta_{b,b'}$ between configurations coupled by $V_\perp$ [Eq.~\eqref{eq:TLS_leakage}] satisfies $\Delta_{b,b'}\le2kh$, independent of $N$. Sector gaps that grow with system size therefore require $H_0$ to be long-range.}

\begin{proof}
Since $H_0$ is diagonal, every configuration $c\in\{0,1\}^N$ is an eigenstate, with energy
\begin{equation}
E(c)=\sum_\alpha h_\alpha(c),
\end{equation}
where $h_\alpha(c)$ is the eigenvalue of $h_\alpha$ on $c$, so $|h_\alpha(c)|\le\|h_\alpha\|$. The gaps $\Delta_{b,b'}$ of Eq.~\eqref{eq:TLS_leakage} are therefore differences $|E(c')-E(c)|$ between configurations coupled by $V_\perp$.

\emph{Single flip.} Let $c^{(i)}$ denote $c$ with site $i$ flipped. Every term not acting on site $i$ takes the same value on $c$ and $c^{(i)}$, so
\begin{equation}
E(c^{(i)})-E(c)=\sum_{\alpha\ni i}\big[h_\alpha(c^{(i)})-h_\alpha(c)\big],
\end{equation}
and each bracket is bounded by $2\|h_\alpha\|$. Hence
\begin{equation}
|E(c^{(i)})-E(c)|\le2\sum_{\alpha\ni i}\|h_\alpha\|\le2h,
\end{equation}
using the short-range condition of Definition~\ref{def:kbody}.

\emph{$k$ flips.} A $k$-body term of $V_\perp$ couples $c$ only to configurations $c'$ differing from it on at most $k$ sites. Flipping these sites one at a time defines a chain $c=c_0\to c_1\to\dots\to c_m=c'$ with $m\le k$, each step a single flip between eigenstates. By the triangle inequality
\begin{equation}
|E(c')-E(c)|\le\sum_{j=1}^m|E(c_j)-E(c_{j-1})|\le2kh .
\end{equation}
This bound is independent of $N$. Contrapositively, a sector gap that grows with $N$ requires $\sum_{\alpha\ni i}\|h_\alpha\|$ to grow without bound for some site $i$, i.e., $H_0$ must be long-range.
\end{proof}

\emph{Example.} For a nearest-neighbor Ising chain, $J\sum_i\sigma_i^z\sigma_{i+1}^z$, a flip changes two bonds and costs at most $4J$ for any $N$. For the long-range Ising interaction of Eq.~\eqref{eq:HAM}, a flip changes $N-1$ bonds, and the cost $\sim J_z\sum_{r}r^{-\alpha}$ grows as $N^{1-\alpha}$ for $\alpha<1$.

\section{Sector Confinement}
\label{sec:SectorConfinement_SI}

We model leakage out of the initial state as a two-level problem, with the
initial state $|0\rangle$ at zero energy coupled to a leaked state $|1\rangle$
($\hbar=1$)
\begin{equation}
H=\begin{pmatrix}0&\lambda\\ \lambda&\Delta\end{pmatrix},
\end{equation}
where $\Delta$ is the energy gap and $\lambda$ the coupling. Starting from
$|0\rangle$, the leaked population oscillates at the generalized Rabi
frequency $\Omega=\sqrt{\Delta^2+4\lambda^2}$
\begin{equation}
\label{eq:rabi}
P_1(t)=\frac{4\lambda^2}{\Omega^2}\sin^2\!\left(\frac{\Omega t}{2}\right)
\le\frac{4\lambda^2}{\Delta^2}.
\end{equation}
For $\Delta\gg\lambda$, $\Omega\simeq\Delta$, and averaging
$\sin^2\to\tfrac12$ over time gives
\begin{equation}
\label{eqSI:TLS}
   P_{\rm leak}\simeq\frac{2\lambda^2}{\Delta^2}.
\end{equation}

\subsection{Asymptotic Scaling}
We now apply this framework to our spin Hamiltonian. Consider an initial state quenched in band $b = 1$, represented in bosonic language as a single-excitation background state, e.g., $|1\rangle = \lvert\uparrow\downarrow\uparrow\cdots\uparrow\rangle$ (where the single excitation resides at site $2$). Leakage out of band $b=1$ into neighboring bands occurs via two distinct perturbative channels governed by the transverse field $B_x$ and the coupling $J_x$. We choose such a state as a representative for band 1 to avoid boundary effects.\\

The single spin-flip perturbation $V_B = B_x \sum_i \sigma_i^x$ can either annihilate the existing excitation ($1 \to 0$) or create a second independent excitation ($1 \to 2$). Because there are $N-1$ available vacant sites to host the new excitation, this yields exactly $N-1$ identical transition channels but ($1 \to 2$) is more likely because the gap is smaller. The perturbation $V_J = J_x \sum_i \sigma_i^x \sigma_{i+1}^x$ acts on pairs of adjacent spins. To transition to band $b=3$, the perturbation must flip a pair of spins that are both adjacent. Consequently, only $N-3$ spins can possibly contribute to the $1 \to 3$ transition.\\

Summing these individual contributions in the highly gapped perturbative regime ($\Delta \gg J_x, B_x$), the total average leakage probability is given by
\begin{equation}
\label{eq:Pleak_exact}
\langle P_{\rm leak}\rangle \approx 2(N-1)\frac{B_x^2}{\Delta_{1,2}^2} + 2(N-3)\frac{J_x^2}{\Delta_{1,3}^2},
\end{equation}
where $\Delta_{1,2}$ and $\Delta_{1,3}$ are the respective energy gaps between the closest bands. When $0 < \alpha < 1$ and large $N$, the energy gaps scale as $\Delta_{1,2} \sim J_z N^{1-\alpha}$ and $\Delta_{1,3} \sim J_z N^{1-\alpha}$, so Eq.~\eqref{eq:Pleak_exact} becomes
\begin{equation}
\langle P_{\rm leak}\rangle \approx  N^{2\alpha - 1}\Bigg[\frac{2B_x^2}{J_z^2}  \left(1 - \frac{1}{N}\right) + \frac{2J_x^2}{J_z^2}  \left(1 - \frac{3}{N}\right)\Bigg].
\end{equation}
This yields the final asymptotic scaling in the thermodynamic limit

\begin{equation}
\label{Pleak_SI}
\langle P_{\rm leak}\rangle \sim \frac{B_x^2 + J_x^2}{J_z^2} N^{2\alpha - 1}.
\end{equation}

\subsubsection{Numerical validation}
\begin{figure}[htbp!]
    \centering
    \includegraphics[width=0.5\linewidth]{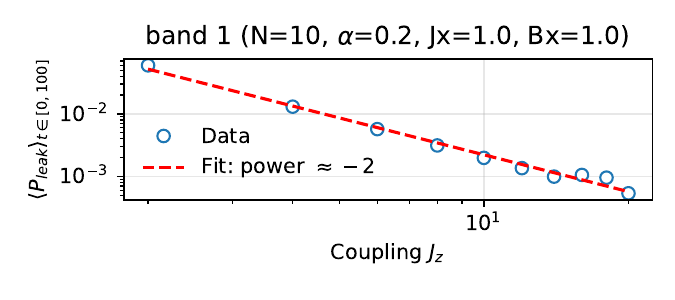}
    \includegraphics[width=0.5\linewidth]{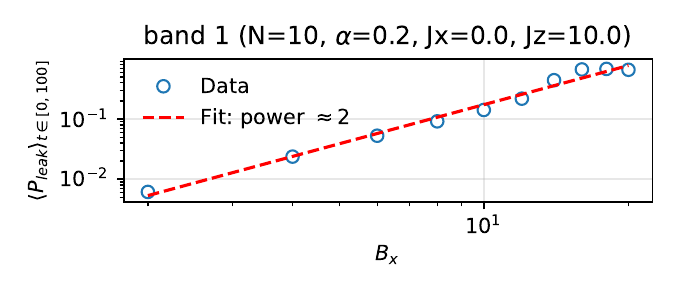}
    \includegraphics[width=0.5\linewidth]{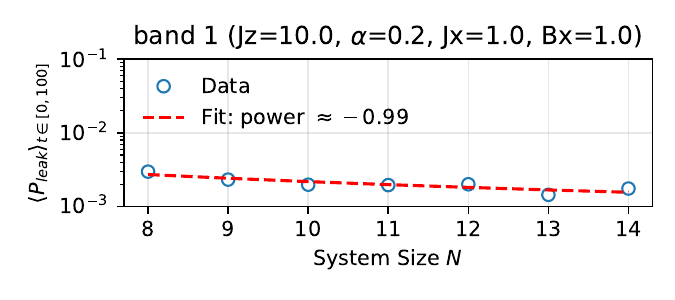}
    \caption{Numerical verification of the leakage scaling in Eq.~\ref{Pleak_SI}. Unless varied, baseline parameters are $N=10$, $\alpha=0.2$, $J_x=B_x=1.0$, and $J_z=10.0$, with leakage averaged over $t\in[0,100]$. Top: Leakage versus $J_z$ shows a power-law decay with an extracted exponent of $\approx -2$, confirming the quadratic suppression $\langle P_{\rm leak} \rangle \sim J_z^{-2}$. Middle: Leakage versus $B_x$ demonstrates the predicted quadratic growth $\langle P_{\rm leak} \rangle \sim B_x^{2}$. Bottom: Finite-size scaling for $N \in [8, 14]$. While severe finite-size effects at these scales prevent a perfect match with the asymptotic power law, the data correctly captures the qualitative downward trend with increasing $N$.}
    \label{fig:PleakSI}
\end{figure}

Fig.~\ref{fig:PleakSI} numerically verifies the predicted scaling relations. Because large system sizes are computationally inaccessible in exact diagonalization, a direct test of the asymptotic $N$-scaling remains limited.

\section{Hard-Core Boson Representation}
\label{HP_Derivation}

In this section, we derive an exact bosonic representation of the Hamiltonian
\begin{equation}
\label{H_custom}
\hat{H}
=
\sum_{i<j} \frac{J_z}{|i-j|^\alpha} \sigma_i^z \sigma_j^z
+
B_x \sum_i \sigma_i^x
+
J_x \sum_i \sigma_i^x \sigma_{i+1}^x .
\end{equation}
The long-range Ising interaction defines the classical background, while the transverse field $B_x$ and the nearest-neighbor $J_x$ term generate quantum fluctuations and transport. We take the fully polarized state
\[
\ket{0} = \ket{\uparrow \uparrow \cdots \uparrow}_z
\]
as the bosonic vacuum, so that each down spin corresponds to one boson. For spin-$1/2$, the Holstein-Primakoff (HP) transformation reads
\begin{equation}
\hat S_i^z = \frac{1}{2} - \hat n_i,
\qquad
\hat S_i^+ = \sqrt{1-\hat n_i}\,\hat a_i,
\qquad
\hat S_i^- = \hat a_i^\dagger \sqrt{1-\hat n_i},
\end{equation}
with $\hat n_i = \hat a_i^\dagger \hat a_i$. The local Hilbert space is two-dimensional, so the bosons are hard-core
\[
\hat n_i \in \{0,1\},
\qquad
(\hat a_i^\dagger)^2 = 0.
\]
On this space $\hat n_i^2 = \hat n_i$, which gives $\sqrt{1-\hat n_i} = 1-\hat n_i$. Since $\hat a_i$ maps $\ket{1}_i \to \ket{0}_i$ and annihilates $\ket{0}_i$, we have $(1-\hat n_i)\hat a_i = \hat a_i$, and likewise $\hat a_i^\dagger(1-\hat n_i) = \hat a_i^\dagger$. The square-root factors therefore act as the identity. Using $\sigma^\mu = 2\hat S^\mu$, we obtain the exact relations
\begin{equation}
\sigma_i^z = 1 - 2\hat n_i,
\qquad
\sigma_i^x = \hat a_i + \hat a_i^\dagger .
\end{equation}

Substituting into Eq.~\eqref{H_custom}, the Ising term becomes
\begin{equation}
\sigma_i^z \sigma_j^z
=
1 - 2(\hat n_i + \hat n_j) + 4\,\hat n_i \hat n_j ,
\end{equation}
and the nearest-neighbor term becomes
\begin{equation}
\sigma_i^x \sigma_{i+1}^x
=
\hat a_i^\dagger \hat a_{i+1}
+
\hat a_{i+1}^\dagger \hat a_i
+
\hat a_i^\dagger \hat a_{i+1}^\dagger
+
\hat a_i \hat a_{i+1} .
\end{equation}
Collecting terms gives
\begin{align}
\label{0thOrder_Final}
\hat H
={}&
J_x \sum_i
\Big(
\hat a_i^\dagger \hat a_{i+1}
+
\hat a_{i+1}^\dagger \hat a_i
+
\hat a_i^\dagger \hat a_{i+1}^\dagger
+
\hat a_i \hat a_{i+1}
\Big)
\nonumber
\\
&+
B_x \sum_i
(\hat a_i + \hat a_i^\dagger)
+
\sum_i V(i)\, \hat n_i
\nonumber
\\
&+
\sum_{i<j} W(i,j)\, \hat n_i \hat n_j
+
E_0 ,
\end{align}
where
\begin{align}
V(i) &= -2J_z \sum_{j \neq i} \frac{1}{|i-j|^\alpha},
\qquad
W(i,j) = \frac{4J_z}{|i-j|^\alpha}, \qquad E_0 = \sum_{i<j} \frac{J_z}{|i-j|^\alpha}.
\end{align}
Eq.~\eqref{0thOrder_Final} is an exact rewriting of Eq.~\eqref{H_custom}, not a low-density approximation. All nonlinearity is carried by the hard-core constraint and the density-density interaction $W(i,j)$. The $B_x$ term creates and annihilates single bosons. The $J_x$ term generates nearest-neighbor hopping and pair creation and annihilation. The long-range $J_z$ interaction produces the position-dependent confinement potential $V(i)$ together with the long-range density-density interaction $W(i,j)$.

\section{Spatial confinement in the single-excitation sector}
\label{sec:SpatialConfinement_SI}

To quantify the robustness of information stored within a confined sector, we consider the dynamics in the single-excitation (\(b=1\)) manifold. In this subspace, the effective Hamiltonian reduces to a single-particle hopping problem in a spatially inhomogeneous potential
\begin{equation}
\hat H^{\rm eff}_{b=1}
=
J_x
\sum_{i=1}^{N-1}
\left(
\hat a_i^\dagger \hat a_{i+1}
+
\mathrm{h.c.}
\right)
+
\sum_{i=1}^{N}
V(i)\hat n_i,
\label{Heffb1_SI}
\end{equation}
where \(J_x\) is the effective hopping amplitude and
\begin{equation}
V(i)
=
-2J_z
\left[
\sum_{r=1}^{i-1}\frac1{r^\alpha}
+
\sum_{r=1}^{N-i}\frac1{r^\alpha}
\right]
\label{eq:spatial_potential}
\end{equation}
is the confinement potential generated by the long-range interactions. The potential difference between neighboring sites is
\begin{equation}
\Delta_i
=
V(i+1)-V(i)
=
-2J_z
\left[
\frac1{i^\alpha}
-
\frac1{(N-i)^\alpha}
\right].
\label{eq:gradient}
\end{equation}
Eq.~\eqref{eq:gradient} shows that the potential is nearly flat near the center of the chain (\(i\approx N/2\)), while the largest gradients occur close to the boundaries. These gradients act as local energy barriers that suppress hopping between neighboring sites.

\subsection{Edge Site (b=1)}

For the edge site ($k=1$), the potential difference is $\Delta_1 = V(2) - V(1)$

\begin{equation}
    \Delta_1 = -2J_z \left( 1 - \frac{1}{(N-1)^\alpha} \right),
\end{equation}

which, as $N \to \infty$ at fixed $\alpha>0$, gives $\Delta_1 \to -2J_z$. When we quench the excitation on site \(k\), $|\psi(0)\rangle = |k\rangle,$ and monitor the return probability
\begin{equation}
P_k(t)
=
|\langle k|\psi(t)\rangle|^2 .
\end{equation}
Expanding the initial state in the eigenbasis \(\{|n\rangle\}\) of the Hamiltonian
\begin{equation}
|\psi(t)\rangle
=
\sum_n
e^{-iE_n t}
|n\rangle
\langle n|k\rangle,
\end{equation}
gives
\begin{equation}
P_k(t)
=
\sum_{n,m}
e^{-i(E_n-E_m)t}
|\langle n|k\rangle|^2
|\langle m|k\rangle|^2.
\end{equation}
The long-time average of the return probability is
\begin{equation}
\overline P_k
=
\lim_{T\rightarrow\infty}
\frac1T
\int_0^T
P_k(t)\,dt .
\end{equation}
For a nondegenerate spectrum, the off-diagonal contributions dephase under the time average, giving us the inverse participation ratio (IPR)
\begin{equation}
\label{eq:IPR_def}
\overline P_k
=
\sum_n
|\langle n|k\rangle|^4 = \text{IPR}.
\end{equation}
The potential is mirror symmetric, $V(i)=V(N+1-i)$, so sites $k$ and $N+1-k$ are degenerate. However, they are connected only at order $N+1-2k$ in the hopping, so the resulting splitting is exponentially small in $N$. Eq.~\eqref{eq:IPR_def} therefore describes the plateau of $P_k(t)$ before the (exponentially long) mirror-tunnelling time; for $N=100$ this splitting is below machine precision.

To determine $\langle n|k\rangle$ analytically, we track how much site $|k\rangle$ projects onto every single eigenstate. We consider the perturbative limit $|\Delta_k|, |\Delta_{k-1}| \gg J_x$, where the hopping term $\hat T$ may be treated as a perturbation to the confinement potential. Using non-degenerate perturbation theory, the first-order unnormalized correction to an unperturbed site state $|k\rangle$ is coupled exclusively to its immediate neighbors $|k\pm1\rangle$

\begin{align}
|\psi_k^{\text{unnorm}}\rangle &= |k\rangle + \sum_{m \neq k} \frac{\langle m | \hat T | k \rangle}{V(k) - V(m)} |m\rangle
\label{eq:first_order_PT}\nonumber\\
&= |k\rangle - \frac{J_x}{\Delta_k}|k+1\rangle + \frac{J_x}{\Delta_{k-1}}|k-1\rangle,
\end{align}
with its norm $\sqrt{\langle\psi_k^{\text{unnorm}}|\psi_k^{\text{unnorm}}\rangle}$

$$\langle\psi_k^{\text{unnorm}}|\psi_k^{\text{unnorm}}\rangle =  1 + \left(\frac{J_x}{\Delta_k}\right)^2 + \left(\frac{J_x}{\Delta_{k-1}}\right)^2.$$

Accounting for normalization up to second order via the expansion $(1+x)^{-1/2} \approx 1 - \frac{1}{2}x$, the true physical eigenstate $|\tilde{\psi}_k\rangle$ becomes
\begin{align}
|\tilde{\psi}_k\rangle \approx& \left[1 - \frac12\left(\frac{J_x}{\Delta_k}\right)^2 - \frac12\left(\frac{J_x}{\Delta_{k-1}}\right)^2\right]\nonumber\\&\left[|k\rangle - \frac{J_x}{\Delta_k}|k+1\rangle + \frac{J_x}{\Delta_{k-1}}|k-1\rangle + \mathcal{O}\left(\frac{J_x^2}{\Delta^2}\right)\right].
\label{eq:normalized_evec}
\end{align}

The leading order overlap probability is
\begin{equation}
|\langle \tilde{\psi}_k|k\rangle|^2 \approx 1 - \left(\frac{J_x}{\Delta_k}\right)^2 - \left(\frac{J_x}{\Delta_{k-1}}\right)^2.
\end{equation}
Correspondingly, the site $|k\rangle$ projects onto the immediate neighboring eigenstates ($n = k \pm 1$) with weights
\begin{equation}
|\langle \tilde{\psi}_{k+1}|k\rangle|^2 \approx \left(\frac{J_x}{\Delta_k}\right)^2, \qquad
|\langle \tilde{\psi}_{k-1}|k\rangle|^2 \approx \left(\frac{J_x}{\Delta_{k-1}}\right)^2.
\end{equation}
Substituting these explicit projections into Eq.~\eqref{eq:IPR_def}, the sum reduces to three dominant terms
\begin{equation}
\overline P_k = |\langle \tilde{\psi}_k|k\rangle|^4 + |\langle \tilde{\psi}_{k+1}|k\rangle|^4 + |\langle \tilde{\psi}_{k-1}|k\rangle|^4.
\end{equation}
Expanding this expression algebraically yields the analytical long-time memory scaling
\begin{equation}
\overline P_k = 1 - 2\left[\left(\frac{J_x}{\Delta_k}\right)^2 + \left(\frac{J_x}{\Delta_{k-1}}\right)^2\right] + \mathcal{O}\left(\frac{J_x^4}{\Delta^4}\right).
\end{equation}
We define the spatial leakage probability, $\langle P^{\rm spatial}_{\rm leak}\rangle_{b=1}$, as the complementary fraction of excitation density that escapes the initial memory state
\begin{equation}
\label{eq:spatial_leakage_SI}
\langle P^{\rm spatial}_{\rm leak}\rangle_{b=1} = 1 - \text{IPR} \approx 2\left[\left(\frac{J_x}{\Delta_k}\right)^2 + \left(\frac{J_x}{\Delta_{k-1}}\right)^2\right].
\end{equation}

The edge state $k=1$ has only one neighbor, so the $\Delta_{k-1}$ term is absent. In the thermodynamic limit, we have
\begin{equation}
\langle P^{\rm spatial}_{\rm leak}\rangle_{b=1} \approx 2(J_x/\Delta_1)^2 \sim \frac12\left(\frac{J_x}{J_z}\right)^2.
\label{eq:edge_leakage_SI}
\end{equation}

Note that Eq.~\eqref{eq:spatial_leakage_SI} establishes that spatial confinement suppresses information loss quadratically. Because the localization condition depends purely on local potential differences, $N$ and $\alpha$ enter only through $\Delta_k$. For the edge site this is the factor $1-(N-1)^{-\alpha}$, which is close to one for large $N$ unless $\alpha$ is small (e.g., $|\Delta_1| \approx 1.20\,J_z$ for $N=100$, $\alpha=0.2$).

\subsubsection{Numerical Verification}

Because the single-excitation Hilbert space scales linearly with $N$, the analytical scaling can be verified exactly via standard numerical diagonalization of $\hat H^{\rm eff}_{b=1}$ in Eq. \ref{Heffb1_SI}.

\begin{figure}[htbp!]
    \centering
    \includegraphics[width=0.5\linewidth]{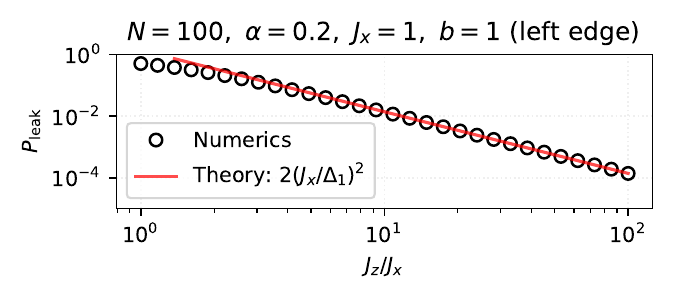}
    \caption{Spatial leakage $\langle P^{\rm spatial}_{\rm leak}\rangle_{b=1}=1-\mathrm{IPR}$ for a single excitation quenched on the edge site ($k=1$) as a function of $J_z/J_x$, for $N=100$ and $\alpha=0.2$. Circles: exact diagonalization of $\hat H^{\rm eff}_{b=1}$. Solid line: first-order prediction $2(J_x/\Delta_1)^2$ [Eq.~\eqref{eq:edge_leakage_SI}]. In this regime the numerics agree with the theory to within $1.5\%$. Deviations appear once $|\Delta_1|\lesssim3J_x$, where higher-order processes involving the next site become relevant.}
    \label{fig:Pleak_SpatialSI}
\end{figure}

\subsubsection{Higher excitation sectors}
\label{sec:MultiExcitation_SI}
In multi-excitation sectors, the energy cost of a hop depends on the total configuration energy $E(c)$, introducing competition between the effective single-particle potential $V$ and the two-body interaction $W$. For an edge excitation at site $1$ with a second excitation at site $m > 2$, moving the edge excitation to site $2$ costs
\begin{align}
\Delta^{(m)}_{1} 
&= \Delta_1 + W(2,m) - W(1,m) \nonumber \\
&= -2J_z \left[1 - (N-1)^{-\alpha}\right] \nonumber\\
&+ 4J_z \left[(m-2)^{-\alpha} - (m-1)^{-\alpha}\right],
\label{eq:edge_step_bm}
\end{align}
where $V$ favors inward motion while $W$ penalizes approaching the partner. Because both contributions scale linearly with $J_z$, their balance depends solely on $\alpha$, $N$, and the partner coordinate $m$. For a partner adjacent at site $m=3$, the step cost reduces to
\begin{equation}
\Delta^{(3)}_{1} = -2J_z\left[1-(N-1)^{-\alpha}\right] + 4J_z\left(1-2^{-\alpha}\right).
\label{eq:edge_step_b2}
\end{equation}
These opposing forces cancel exactly at $\alpha^*$, defined by $2(1-2^{-\alpha^*}) = 1-(N-1)^{-\alpha^*}$ ($\alpha^* \approx 0.98$ for $N=100$, and $\alpha^* \to 1$ as $N \to \infty$). At this resonance, the edge excitation delocalizes. As $m$ increases, the repulsive correction rapidly decays, restoring edge confinement. Away from resonance, Eq.~\eqref{eq:edge_leakage} generalizes to
\begin{equation}
\langle P_{\rm leak}^{\rm spatial}\rangle \approx 2 \sum_{c'} \left( \frac{J_x}{E(c') - E(c)} \right)^2,
\end{equation}
summed over all configurations $c'$ reachable from $c$ by a single hop of either excitation.

\subsection{Arbitrary excitation sector: optimal $\alpha$}
\label{sec:optimal_alpha}

The local condition for Stark confinement requires the potential gap between adjacent sites to overcome the kinetic bandwidth scale, $\vert{}\delta V(i)\vert{} \ge 2J_x$, which reduces to
\begin{equation}
g_i(\alpha) \equiv i^{-\alpha} - (N-i)^{-\alpha} \ge \frac{J_x}{J_z},
\end{equation}
where $\vert{}\delta V(i)\vert{} = 2J_z g_i(\alpha)$. For the outermost bond ($i=1$), the condition simplifies because $\ln 1 = 0$, sending $\alpha_{\rm opt}(1) \to \infty$. For any interior site $1 < i < N/2$, the tilt vanishes in both the uniform ($\alpha \to 0$) and extreme short-range ($\alpha \to \infty$) limits
\begin{equation}
g_i(0) = 0, \qquad \lim_{\alpha \to \infty} g_i(\alpha) = 0.
\end{equation}
Because $g_i(\alpha) > 0$ for $\alpha > 0$, the function admits a unique maximum determined by $dg_i/d\alpha = 0$
\begin{equation}
\ln(N-i)\,(N-i)^{-\alpha} = \ln i\;i^{-\alpha}
\implies
\alpha_{\rm opt}(i) = \frac{\ln\!\left[\frac{\ln(N-i)}{\ln i}\right]}{\ln\!\left(\frac{N-i}{i}\right)}.
\end{equation}

\section{Optimal encoding}
\label{sec:optimal_encoding}

Every choice of pair totals $\{t_p^{(0)}\}$ and logical pair $(S,S')$ passes the same symmetry checks (Sec.~\ref{sec:error-detection}). The choices differ in how strongly the Hamiltonian protects them. Here we quantify this protection through the intra-sector leakage generated by $H^b_{\rm eff}=T+U$, and select the encoding that minimizes the leakage.

\paragraph{Choice of sector}
The smallest sector hosting a logical qubit is $b=4$ (for $b=2$, $\dim\mathcal C=1$), with code distance $d=\min(d_X,d_Z)=2$ (Theorem~\ref{thm:z-preserve}). At the same time, the inter-sector gap shrinks with $b$ [Eq.~\eqref{eq:gap_scaling}], increasing sector leakage. We therefore work at $b=4$.

\paragraph{Leakage measure}
Each codeword $|v_S\rangle$ is used as an initial state. Its intra-sector leakage is the long-time-averaged loss of return probability
\begin{equation}
\langle P^{\rm spatial}_{\rm leak}\rangle(S)=1-\lim_{\tau\to\infty}\frac1\tau\int_0^\tau dt\,\big|\langle v_S|e^{-iH^b_{\rm eff}t}|v_S\rangle\big|^2 .
\label{eq:L_def}
\end{equation}
Since $[H^b_{\rm eff},\mathcal{R}]=0$ and $\mathcal{R}|v_S\rangle=|v_S\rangle$, only $\mathcal{R}$-even eigenstates contribute. The $\mathcal{R}$-even block carries no further symmetry, and for $\alpha>0$ its spectrum is nondegenerate, so the time average reduces to the inverse participation ratio [Eq.~\eqref{eq:IPR_def}]
\begin{equation}
\langle P^{\rm spatial}_{\rm leak}\rangle(S)=1-\sum_{n\in\text{even}}|\langle n|v_S\rangle|^4 .
\label{eq:L_IPR}
\end{equation}

\paragraph{Leakage as a sum of two-level channels}
When excitation $i\in c$ hops to an empty neighbor $j=i\pm1$, only the terms of $E(c)$ involving it change, so the hop costs
\begin{equation}
\Delta_{i\to j}(c)=V(j)-V(i)+\sum_{l\in c,\,l\neq i}\big[W(j,l)-W(i,l)\big].
\label{eq:hop_gap}
\end{equation}
The Stark step $V(j)-V(i)$ pulls excitations toward the center, and the repulsion pushes them apart; where the two cancel the hop is resonant [cf.\ Eq.~\eqref{eq:edge_step_b2}]. If every hop is off-resonant, $|\Delta_k|\gg J_x$, first-order perturbation theory gives, exactly as for $b=1$ [Eq.~\eqref{eq:spatial_leakage_SI}]
\begin{equation}
\langle P^{\rm spatial}_{\rm leak}\rangle(S)\simeq2\sum_k\Big(\frac{J_x}{\Delta_k(S)}\Big)^2=\Lambda(S;N,\alpha)\Big(\frac{J_x}{J_z}\Big)^2,
\label{eq:TLS_sum}
\end{equation}
summed over all hops from $|S\rangle$. Each hop is an independent two-level channel    [Eq.~\eqref{eq:TLS_leakage}]. The same result holds for the codeword $|v_S\rangle$, since $S$ and $S^c$ share no hop neighbors and mirror-related hops have equal gaps. Since $V,W\propto J_z$, every gap $\Delta_k$ is proportional to $J_z$, so varying $J_z/J_x$ rescales all $P^{\rm spatial}_{\rm leak}(S)$ by the same factor, and the ranking of encodings depends only on $N$ and $\alpha$.

\subsection{Simulations: Closed System}
\label{subsec:encoding_results}

\paragraph{Dependence on $\alpha$.}
In the admissible range the optimal pair is always edge-heavy, with an empty bulk, but its identity changes with $\alpha$ [Fig.~\ref{Fig1}(f)]. Near $\alpha=0.4$ several edge encodings reach comparable leakage, so the protection does not hinge on a finely tuned choice. Away from its own window a fixed pair can degrade by two orders of magnitude, when one of its hop gaps in Eq.~\eqref{eq:hop_gap} passes through zero, so the encoding must be chosen at the operating $\alpha$. The spikes near $\alpha\approx0.9$, shared by all edge encodings, are the edge resonance of Eq.~\eqref{eq:edge_step_b2}. Beyond it the optimum moves into the bulk [Fig.~\ref{Fig1}, $\alpha=1$].

\paragraph{Dependence on $J_z/J_x$.}
At fixed $\alpha$ the optimal pair does not change with $J_z/J_x$, since the ratio rescales all hop gaps uniformly, and $\langle P^{\rm spatial}_{\rm leak}\rangle_{\rm pair}\propto(J_x/J_z)^2$ [Fig.~\ref{Fig1}(e)], as predicted by Eq.~\eqref{eq:TLS_sum}. The two-level sum matches exact diagonalization for $J_z/J_x\gtrsim20$. The optimal sector $b$ at fixed $N$ is left open for future work.

\paragraph{Dependence on $N$.}
Fig.~\ref{Fig1}(d) shows the optimal pair for $14\le N\le30$. At every $N$ the optimal code occupies the steep edge slopes and leaves the flat center empty. For $N\le12$ the chain has too few mirror pairs for a well-separated code, and the leakage is irregular. Beyond this, $\langle P^{\rm spatial}_{\rm leak}\rangle_{\rm pair}$ decreases and saturates at $\langle P^{\rm spatial}_{\rm leak}\rangle_{\rm pair}\approx2.5\times10^{-3}$ for $N\gtrsim24$. This saturation follows from the edge Stark step, $|\delta V_1|=2J_z[1-(N-1)^{-\alpha}]\to2J_z$, which becomes independent of $N$ for large chains: the intra-sector protection reaches an $N$-independent floor, while the sector leakage continues to decrease with $N$ [Eq.~\eqref{eq:sector_leakage}].

\vspace{10pt}

\subsection{Memory under local and collective noise}
\label{sec:memory_SI}

During a storage round of duration $\tau$, the chain evolves under
\begin{equation}
\dot\rho=-i[H,\rho]+\mathcal D[L_c]\rho
+\sum_{i=1}^N\sum_{\mu\in\{x,y,z\}}\mathcal D[L_i^\mu]\rho,
\label{eq:lindblad_full}
\end{equation}
with $H$ from Eq.~\eqref{eq:HAM}, local noise $L_i^\mu=\sqrt{\gamma_\mu}\,\sigma_i^\mu$,
collective dephasing $L_c=\sqrt{\gamma_c}\sum_i\sigma_i^z$, and
$\mathcal D[L]\rho=L\rho L^\dagger-\tfrac12\{L^\dagger L,\rho\}$.

\begin{lemma}[Noise as random Pauli kicks]
\label{lem:kicks}
Under Eq.~\eqref{eq:lindblad_full}, local noise acts as random Pauli kicks.
During a time $\tau$, each site receives a $\sigma^\mu$ kick with probability
$\gamma_\mu\tau+\mathcal O\big((\gamma_\mu\tau)^2\big)$. This probability does not
depend on the state, and kicks on different sites and of different types are
independent. Between kicks, the state evolves under $H$. Collective dephasing
acts trivially on any state within a fixed excitation sector.
\end{lemma}

\begin{proof}
Consider the dephasing channel on a single site $k$, with
$L_k^z=\sqrt{\gamma_z}\,\sigma_k^z$. Since $\sigma^z$ is Hermitian and
squares to the identity, $L_k^{z\dagger}L_k^z=\gamma_z\mathbb I$, and the
dissipator reduces to
\begin{equation}
\mathcal D[L_k^z]\rho=\gamma_z\big(\sigma_k^z\rho\,\sigma_k^z-\rho\big).
\end{equation}

Since $$\mathcal D[L]\rho=L\rho L^\dagger-\tfrac12\{L^\dagger L,\rho\},$$
and $L\rho L^\dagger=\gamma_z\,\sigma_k^z\rho\,\sigma_k^z$, and $\tfrac12\{L^\dagger L,\rho\}=\tfrac12\gamma_z(\rho+\rho)=\gamma_z\rho.$ Over a short time $dt$, $\rho(t+dt)=\rho(t)+\dot\rho(t)\,dt$, which to first order in $dt$ can be written as

$$\rho(t+dt)=\rho-i\,dt\,[H,\rho]+\gamma_z dt\,(\sigma_k^z\rho\,\sigma_k^z-\rho).$$

Let $K_1\equiv\sqrt{\gamma_z dt}\,\sigma_k^z$

$$K_1\rho K_1^\dagger=\gamma_z dt\,\sigma_k^z\rho\,\sigma_k^z.$$
Since $K_1^\dagger K_1=\gamma_z dt\,\mathbb I$, the no-kick branch must have $K_0^\dagger K_0=(1-\gamma_z dt)\,\mathbb I$, since the two outcomes must sum to one, $K_0^\dagger K_0+K_1^\dagger K_1=\mathbb I$. Let $K_0\equiv\mathbb I-iH\,dt-\tfrac12\gamma_z dt$, then

\begin{align}
    K_0\rho K_0^\dagger&=\big(\mathbb I-iH\,dt-\tfrac12\gamma_z dt\big)\,\rho\,\big(\mathbb I+iH\,dt-\tfrac12\gamma_z dt\big)\nonumber\\
&=\rho-i\,dt\,[H,\rho]-\gamma_z dt\,\rho+\mathcal O(dt^2).
\end{align}
Adding the two gives 
\begin{equation}
\rho(t+dt)=K_0\rho K_0^\dagger+K_1\rho K_1^\dagger.
\label{eq:kraus_step}
\end{equation}
The two terms are the two possible outcomes of the time step: either nothing happens, or the site receives a kick $\sigma_k^z$. By the Born rule, outcome $K$ occurs with probability $\mathrm{Tr}(K^\dagger K\rho)$. Since $K_1^\dagger K_1=\gamma_z dt\,\mathbb I$ and $K_0^\dagger K_0=(1-\gamma_z dt)\,\mathbb I+\mathcal O(dt^2)$
\begin{equation}
p_{\rm kick}=\gamma_z\,dt,\qquad p_0=1-\gamma_z\,dt,
\end{equation}
independently of $\rho$. Between kicks, the state simply evolves under $H$.

We now divide $[0,\tau]$ into $M$ steps of length $dt=\tau/M$. Each step
gives a kick with the same probability $q=\gamma_z\tau/M$, and since the bath
is Markovian, different steps are independent. The number of kicks is
therefore binomially distributed
\begin{equation}
P_M(n)=\binom{M}{n}q^n(1-q)^{M-n},
\end{equation}
and in the limit $M\to\infty$ at fixed mean $Mq=\gamma_z\tau$ this becomes
the Poisson distribution
\begin{equation}
P(n)=e^{-\gamma_z\tau}\frac{(\gamma_z\tau)^n}{n!}.
\end{equation}
The site is therefore kicked at least once with probability
$1-e^{-\gamma_z\tau}\simeq\gamma_z\tau$.
If the kicks commute with the evolution between them, they can be moved to
the beginning of the round, and since $(\sigma_k^z)^2=\mathbb I$, an even
number of kicks acts as the identity. Only the parity of $n$ then matters,
and summing over odd $n$

\begin{equation}
P_{\rm odd}=e^{-\gamma_z\tau}\sum_{n\,{\rm odd}}\frac{(\gamma_z\tau)^n}{n!}
=e^{-\gamma_z\tau}\sinh(\gamma_z\tau)
=\tfrac12\big(1-e^{-2\gamma_z\tau}\big).
\end{equation}
The same argument applies to $\sigma^x$ and $\sigma^y$, which also square to
the identity, with rates $\gamma_x$ and $\gamma_y$. Since the dissipators of
different sites and types simply add in Eq.~\eqref{eq:lindblad_full}, and two
kicks in the same step occur with probability $\mathcal O(dt^2)$, the kicks on
different sites and of different types are independent. Finally, on the sector with $b$ excitations,
$\sum_i\sigma_i^z=\sum_i(1-2\hat n_i)=N-2b$, so $L_c=\sqrt{\gamma_c}(N-2b)$ is
a number there. For any $\rho$ supported in that sector,
$\mathcal D[L_c]\rho=\gamma_c(N-2b)^2(\rho-\rho)=0$.
\end{proof}

\textbf{Setup: The storage round}\\
A logical state is stored for a time $\tau$ under Eq.~\eqref{eq:lindblad_full}, after which we measure $\hat N$, $\mathcal R$, the pair totals $t_p$, and the products $\hat s_p\hat s_q$. A storage round has two outcomes: it is \emph{flagged} (some check fails, and the round is discarded) or \emph{accepted}. Eq.~\eqref{eq:kraus_step} is exact to first order in $dt$. To reach $\tau$, we concatenate $M = \tau/dt$ steps, yielding $(3N+1)^M$ possible sequences of $K_0$ (no kick) and $K_1$ ($3$ Pauli kick types per site)
$$\rho(\tau)=\sum_{\rm strings}(K\cdots K)\,\rho\,(K\cdots K)^\dagger.$$
Each string corresponds to a specific kick history. We evaluate this against the intended logical evolution $U_L(\tau)$—the noiseless evolution of the two codewords, including known and tracked second-order hopping shifts (Remark~1). Because the two codewords have different unperturbed energies, the logical qubit precesses; this precession is not an error, so the target state is the evolved state rather than the bare input. 

Fidelity is evaluated conditionally on the accepted rounds using the entanglement fidelity. We maximally entangle the logical qubit with an unmeasured, noiseless reference, $|\Phi\rangle=(|0_L\rangle|0\rangle+|1_L\rangle|1\rangle)/\sqrt2$, which renders the benchmark sensitive to all logical error channels simultaneously (e.g., avoiding the blind spot of $|0_L\rangle$ to logical $Z$).  

Let $P$ project onto the codespace (where all checks pass), and let $\rho(\tau)$ be the joint state of the chain and reference. The acceptance probability is
\begin{equation}
    p_{\rm acc}=\mathrm{Tr}\big[(P\otimes I)\,\rho(\tau)\big],
    \label{eq:pacc}
\end{equation}
and the post-selected, normalized state is
$$\rho_{\rm acc}=\frac{(P\otimes I)\,\rho(\tau)\,(P\otimes I)}{p_{\rm acc}}.$$
Its fidelity with the ideal target state $|\Phi_{\rm id}\rangle=(U_L(\tau)\otimes I)|\Phi\rangle$ is
$$F_{e|\rm acc}=\langle\Phi_{\rm id}|\rho_{\rm acc}|\Phi_{\rm id}\rangle.$$
We then define
\begin{equation}
p_{\rm flag}=1-p_{\rm acc},\qquad
\varepsilon=p_{\rm acc}\big(1-F_{e|\rm acc}\big),
\label{eq:eps_def}
\end{equation}
where $\varepsilon$ is the probability that a round is accepted \emph{and} corrupted. If the conditioned logical channel is a Pauli channel, $\varepsilon$ corresponds to the total logical error rate.\\

\textbf{Step 1: a round is a mixture of kick histories.}
By Lemma~\ref{lem:kicks}, local noise acts as Pauli kicks. We label a kick by $k=(j,\mu)$, denoting $\sigma^\mu_j$ on site $j$ ($\mu\in\{x,y,z\}$), occurring at rate $\gamma_k=\gamma_\mu$ independently of the state. There are $3N$ distinct kick types with total rate $\Gamma=\sum_k\gamma_k=N(\gamma_x+\gamma_y+\gamma_z)$. Between kicks, the chain evolves under $U(t)=e^{-iHt}$, while the reference remains isolated.

A \emph{history} $h$ (a quantum trajectory) records what happened during one round. $h$ specifies the number of kicks $n\ge0$, their types $k_1,\dots,k_n$, and their arrival times $0<t_1<\dots<t_n<\tau$. For each history $h$, the pure conditional output state is
\begin{equation}
|\psi_h\rangle=\big(U(\tau-t_n)\,\sigma_{k_n}\,U(t_n-t_{n-1})\cdots\sigma_{k_1}\,U(t_1)\otimes I\big)|\Phi\rangle
\end{equation}
Averaging over all unobserved histories gives the mixture
\begin{equation}
\rho(\tau)=\sum_h p_h\,|\psi_h\rangle\langle\psi_h|,
\qquad p_h=e^{-\Gamma\tau}\,\gamma_{k_1}\cdots\gamma_{k_n},
\label{eq:histories}
\end{equation}
where $\sum_h$ denotes $\sum_{n\ge0}\sum_{k_1,\dots,k_n}\int_{0<t_1<\dots<t_n<\tau} dt_1\cdots dt_n$. The weight $p_h$ is the probability density of history $h$: each factor $\gamma_{k_i}dt_i$ is the marginal probability of kick $k_i$ in interval $dt_i$, and $e^{-\Gamma\tau}$ is the Poissonian survival probability of no additional events.

\textbf{Step 2: what one history does to the logical qubit.}
For a history $h$, write its evolution as
$V_h=U(\tau-t_n)\,\sigma_{k_n}\,U(t_n-t_{n-1})\cdots\sigma_{k_1}\,U(t_1)$,
so that $|\psi_h\rangle=(V_h\otimes I)|\Phi\rangle$. Let $P$ be the projector onto the codespace, the states that pass all checks. The checks are measured only at the end of the round, and the input starts in the codespace, so the part of the history that passes is $PV_hP$. Here the left $P$ is the final projection and the right $P$ restricts to codespace inputs. The codewords have different energies, so even with no kicks the logical qubit evolves: for the no-kick history, $V_h=U(\tau)$ and $PU(\tau)P\simeq U_L(\tau)=\mathrm{diag}(e^{-iE_0\tau},e^{-iE_1\tau})$ up to leakage, where $E_0,E_1$ include the second-order hopping shifts.

Therefore, we define the \emph{accepted operator}
\begin{equation}
\mathcal A_h=U_L(\tau)^\dagger\,P\,V_h\,P ,
\label{eq:accepted_op}
\end{equation}
a $2\times2$ matrix on the logical qubit. The factor $U_L(\tau)^\dagger$
removes the intended evolution, so a history that does the right thing has
$\mathcal A_h\propto I$. For a single kick, $\mathcal A_h$ is the
dressed-error operator $PU(\tau-t)\sigma_kU(t)P$, up to this frame. Every
history falls into one of three classes
\begin{itemize}
\item $\mathcal A_h=0$: nothing survives the checks. The history is
\emph{flagged}.
\item $\mathcal A_h=c\,I$: the accepted part is exactly the intended
state, with amplitude $c$ ($|c|^2$ is the probability that it passes).
The history is \emph{harmless}.
\item Otherwise: the accepted part differs from the intended state. The
history is \emph{silent}.
\end{itemize}

The accepted part of the history is $\mathcal A_h|\Phi\rangle$, and in
this frame, the ideal output is $|\Phi\rangle$ itself. 
Since $\ket{\psi_h}$ is the state of a single history. Eq. \eqref{eq:pacc} then gives 

\begin{align}
    p_{{\rm acc},h}&=\mathrm{Tr}\big[P|\psi_h\rangle\langle\psi_h|\big]=\langle\Phi|V_h^\dagger PV_h|\Phi\rangle\nonumber\\&=\langle\Phi|\,PV_h^\dagger P\,U_L\;U_L^\dagger\,PV_hP\,|\Phi\rangle=\langle\Phi|\mathcal A_h^\dagger\mathcal A_h|\Phi\rangle
\end{align}
Since $|\psi_h\rangle=V_h|\Phi\rangle$, $P|\Phi\rangle=|\Phi\rangle$, $P=PP$ and $U_L$ is unitary on the codespace, so $U_LU_L^\dagger=P$ there. From \eqref{eq:accepted_op}, and \eqref{eq:eps_def} 

\begin{align}
p_{{\rm acc},h}&= \langle\Phi|\mathcal A_h^\dagger\mathcal A_h|\Phi\rangle
=\tfrac12\mathrm{Tr}\,\mathcal A_h^\dagger\mathcal A_h,\nonumber\\
\varepsilon_h&=p_{{\rm acc},h}-|\langle\Phi|\mathcal A_h|\Phi\rangle|^2
=\tfrac12\mathrm{Tr}\,\mathcal A_h^\dagger\mathcal A_h
-\tfrac14|\mathrm{Tr}\,\mathcal A_h|^2 ,
\label{eq:per_history}
\end{align}

where the factor $\tfrac12$ comes from the maximally entangled input. The
first line is the probability of acceptance, the subtracted term is the
probability of acceptance with the correct state, and their difference
$\varepsilon_h$ is the probability of acceptance with the wrong state. Both totals are linear in $\rho(\tau)$, so by Eq.~\eqref{eq:histories}, summed over all the histories
\begin{equation}
p_{\rm acc}=\sum_h p_h\,p_{{\rm acc},h},\qquad
\varepsilon=\sum_h p_h\,\varepsilon_h .
\end{equation}

$\mathcal A_h$ is written in the codeword basis $\{|0_L\rangle,|1_L\rangle\}$, so each entry is a matrix element, and each column shows what happens to one input

\begin{align}
    a&=\langle0_L|\mathcal A_h|0_L\rangle,\quad b=\langle1_L|\mathcal A_h|1_L\rangle,\nonumber\\ v&=\langle1_L|\mathcal A_h|0_L\rangle,\quad u=\langle0_L|\mathcal A_h|1_L\rangle.
\end{align}
For

\begin{equation}
\mathcal A_h=\begin{pmatrix} a & u\\ v & b\end{pmatrix},
\end{equation}
the diagonal entries $a$ and $b$ are the amplitudes for each codeword to
return to itself, and the off-diagonal entries $u$ and $v$ are the
amplitudes for one codeword to turn into the other. Eq.~\eqref{eq:per_history} then gives
\begin{equation}
\varepsilon_h=\tfrac14|a-b|^2+\tfrac12\big(|u|^2+|v|^2\big).
\label{eq:diag_eps}
\end{equation}

The second term is a logical bit flip: the history has coupled the two
codewords. The first term is present even when the codewords are not
coupled. It vanishes only if both codewords return in the same way,
$a=b$. A difference in modulus means one codeword passes the checks more
often than the other, which tilts the accepted state. A difference in
phase is a logical $Z$ rotation. The harmless case $\mathcal A_h=cI$ is
exactly $a=b$, $u=v=0$.\\

\textbf{Step 3: sort the histories by number of kicks.}
Integrating $p_h$ over all $n$-kick histories gives the Poisson weight $P(n)\sim(\Gamma\tau)^n$. A history with $n$ kicks has probability of order $(\Gamma\tau)^n$, so the expansion requires $\Gamma\tau\sim N\gamma\tau\ll1$. We treat no kicks
(Table~\ref{tab:budget_coherent}), one kick
(Table~\ref{tab:budget_one_kick}), two kicks
(Table~\ref{tab:budget_two_kicks}), and three or more
(Table~\ref{tab:budget_higher}) in turn. Throughout
\begin{equation}
\ell_S(t)=1-\big\|P\,U(t)|v_S\rangle\big\|^2
\label{eq:ell_def}
\end{equation}
is the \emph{leakage} of $|v_S\rangle$ at time $t$. The checks act only at $t=\tau$, so what matters is the leaked weight at that moment, $\ell_S(\tau)$; weight that has returned by $\tau$ is not flagged. During the round $\ell_S(t)$ oscillates about its time average, so $\ell_S(\tau)$ can lie above or below that average, and we write $\ell_{\max}$ for the largest value it reaches.

\medskip
\begin{theorem}\label{thm:memory}
(Heralded memory under confinement).

Let $0<\alpha<1/2$, $J_z\gg J_x,B_x$ and $J_z\tau\gg1$. Let the
codewords $|0_L\rangle=|v_S\rangle$ and $|1_L\rangle=|v_{S'}\rangle$ occupy
$2K$ active pairs, none at the center and away from hop resonances, with $x=|S\cap S'|$,
$\Delta=S\triangle S'$ and $\delta=E(S')-E(S)$. Let $d$ be the smallest
number of nearest-neighbor hops that carries $|S\rangle$ into $|S'\rangle$
or $|S'^c\rangle$. Assume $|\delta|\gg g_d$ and $g_N\tau\ll1$, with $g_d$
and $g_N$ defined in Table~\ref{tab:budget_coherent}. To leading order in
$\gamma_\mu\tau$ and $J_x/J_z$, every single error is flagged or harmless, and
\begin{equation}
p_{\rm flag}\simeq N(\gamma_x+\gamma_y)\tau+4K\gamma_z\tau+\bar\ell(\tau),
\label{eqSI:pflag}
\end{equation}
\begin{align}
\varepsilon&\simeq16x(K-x)\,(\gamma_z\tau)^2
+\frac N8(\gamma_x+\gamma_y)^2\tau^2+\varepsilon_{\rm coh},
\label{eqSI:eps}\\
\varepsilon_{\rm coh}&=\mathcal O\big(\ell_{\max}^2\big)+\frac{4g_d^2}{\delta^2}.
\nonumber
\end{align}
Here $\bar\ell(\tau)=\tfrac12[\ell_S(\tau)+\ell_{S'}(\tau)]$ is the
noiseless leakage of the codewords at the end of the round [Eq.~\eqref{eq:ell_def}], whose average over $\tau$ is
$P^{\rm spatial}_{\rm leak}+P^{\rm sector}_{\rm leak}$; $\ell_{\max}$
is its largest value during the round. Collective dephasing causes no
error.
\end{theorem}

\begin{proof}
\medskip
\noindent\textbf{A. No kicks: only coherent processes.}
\begin{table*}[htpb!]
\centering
\small
\setlength{\tabcolsep}{5pt}
\begin{tabular}{lllll}
\hline\hline
 & Process & Probability & Outcome & Enters \\
\hline
A1 & Hop out of the code & part of $\bar\ell(\tau)$; average $P^{\rm spatial}_{\rm leak}$ & flagged ($t_p$) & $p_{\rm flag}$ \\
A2 & Sector change ($B_x$, pair creation) & part of $\bar\ell(\tau)$; average $P^{\rm sector}_{\rm leak}$ & flagged ($\hat N$) & $p_{\rm flag}$ \\
A3 & Unequal return amplitudes & -- & tilt and residual phase & $\varepsilon=\mathcal O(\ell_{\max}^2)$ \\
A4 & $d=4$ hops from $|S\rangle$ to $|S'\rangle$ & $\le4g_d^2/\delta^2$ & logical $X$ & $\varepsilon$ \\
A5 & Tunneling to the spin-flipped codeword & $\sin^2(g_N\tau)$ & flagged ($\hat N$) & $p_{\rm flag}$, negligible \\
\hline\hline
\end{tabular}
\caption{Coherent processes during a storage round (no kicks), to leading
order in $J_x/J_z$ and $B_x/J_z$, evaluated at the end of the round. The
couplings are $g_d\sim J_x^d/\Delta E^{d-1}$ between the two codewords ($g_4\sim J_x^4/\Delta E^3$ for the minimal code, $d=4$), with
$\Delta E\sim J_z$ the cost of an intermediate configuration, and
$g_N\sim J_x(J_x/\Delta E_{\rm sec})^{(N-4K)/2-1}$ between a codeword and
its spin-flipped partner, with $\Delta E_{\rm sec}\sim J_zN^{1-\alpha}$ the
sector gap.}
\label{tab:budget_coherent}
\end{table*}
With no kicks, $V_h=U(\tau)$, so $\mathcal A=U_L^\dagger\,PU(\tau)P.$ The chain mostly stays where it started, so $\mathcal A$ is nearly diagonal, with entries $a_S=\langle v_S|\mathcal A|v_S\rangle$ and $a_{S'}$. Whatever has left the codespace is missing from $a_S$, so $|a_S|^2\simeq1-\ell_S(\tau)$. Confinement makes every change of configuration off-resonant and suppressed. Hops and sector changes are the coherent mechanisms that move weights away from a codeword:

\emph{A1, one hop (flagged).} $J_x$ moves an excitation to a neighboring
empty site. This changes the totals $t_p$ of two pairs, so a check fails.
The time average of this weight is $P^{\rm spatial}_{\rm leak}$. Enters
$p_{\rm flag}$ through $\bar\ell(\tau)$.

\emph{A2, sector change (flagged).} $B_x$ and the pair-creation part of
$J_x$ change the excitation number $b$. Each such move crosses a sector
gap $\Delta E_{\rm sec}\sim J_zN^{1-\alpha}$, and its time average is
$P^{\rm sector}_{\rm leak}$ [Eq.~\eqref{eq:sector_leakage}]. It is caught
by $\hat N$. Enters $p_{\rm flag}$ through $\bar\ell(\tau)$.

\emph{A3, unequal return of the two codewords (silent, small).} The leaked weight of A1 and A2 is flagged, so it enters $p_{\rm flag}$, not $\varepsilon$. What passes is each codeword with its amplitude and phase changed at second order in the hopping, i.e.\ by $\mathcal O(\ell)$, by different amounts for the two codewords. By Eq.~\eqref{eq:diag_eps} the silent error is quadratic in this difference, $\varepsilon_{\rm A3}\lesssim\tfrac14\ell_{\max}^2\lesssim\langle P_{\rm leak}\rangle^2$, using that each two-level channel peaks at twice its time average [Eq.~\eqref{eq:rabi}], so $\ell_{\max}\lesssim2\langle P_{\rm leak}\rangle$. Enters $\varepsilon$.

\emph{A4, hopping to the other codeword (silent).} The codewords are $d=4$ hops apart, so $H$ couples them only at fourth order, $g_4\sim J_x^4/J_z^3$, giving a logical $X$ that passes every check. Detuned by $\delta$, the transfer is at most $4g_4^2/\delta^2$ [Eq.~\eqref{eq:TLS_leakage}]: below $10^{-11}$ for $J_z/J_x=100$ and $|\delta|\gtrsim J_x$. Enters $\varepsilon$.

\emph{A5, tunneling to the spin-flipped codeword (flagged).} Each codeword is degenerate with its spin-flipped partner, which has $b\to N-b$. Reaching it takes many sector-changing steps, so the transfer is far smaller than A2 for $g_N\tau\ll1$, and like A2 it is flagged by $\hat N$. Enters $p_{\rm flag}$, negligibly.

\medskip
\noindent\textbf{B. One kick.}
\begin{table*}[htpb!]
\centering
\small
\setlength{\tabcolsep}{5pt}
\begin{tabular}{lllll}
\hline\hline
 & Kick & Probability & Outcome & Enters \\
\hline
B1 & $X$ on any site & $N(\gamma_x+\gamma_y)\tau$ & flagged ($\hat N$) & $p_{\rm flag}$ \\
B2 & $Z$ on an active site & $4K\gamma_z\tau$ & flagged ($\mathcal R$) & $p_{\rm flag}$ \\
B3 & $Z$ on an inactive site & $(N-4K)\gamma_z\tau$ & no effect & -- \\
B4 & $Z$ with hops (hop, kick, hop back) & $4K\gamma_z\tau$ & silent part of order $\ell_{\max}^2$ & $\varepsilon$, subleading \\
\hline\hline
\end{tabular}
\caption{One kick during a storage round, to leading order in
$\gamma_\mu\tau$. $X$ stands for either flip, $X$ or $Y$. No single kick
is silent in the confined limit $J_x/J_z\to0$.}
\label{tab:budget_one_kick}
\end{table*}
From here on $X$ stands for either flip, $X$ or $Y$: both change the spin
($Y=iXZ$), with combined rate $\gamma_x+\gamma_y$. A specific kick occurs
once during the round with probability $\gamma_k\tau$. There are three
cases, by kick type and site
\begin{itemize}
\item $X$ on any site: flagged (B1);
\item $Z$ on an active site: flagged (B2);
\item $Z$ on an inactive site: harmless (B3).
\end{itemize}
A fourth, subleading effect combines a $Z$ kick with hops (B4). No single
kick is silent in the confined limit $J_x/J_z\to0$.

\emph{B1, $X$ on any site (flagged).} An $X$ kick changes the excitation
number by one on every branch, wherever it lands, so $\mathcal A=0$ and
$\hat N$ catches it. Summed over the $N$ sites this gives
$N(\gamma_x+\gamma_y)\tau$. Enters $p_{\rm flag}$.

\emph{B2, $Z$ on an active site (flagged).} By Lemma~\ref{lemma:z-action},
a $Z$ on a site of pair $p$ acts as $\pm\hat s_p$ on the codespace, which
has opposite signs on $|S\rangle$ and $|S^c\rangle$. The codeword
$(|S\rangle+|S^c\rangle)/\sqrt2$ becomes
$\pm(|S\rangle-|S^c\rangle)/\sqrt2$, which is reflection odd, so
$\mathcal A=0$ and $\mathcal R$ catches it. Summed over the $4K$ active
sites this gives $4K\gamma_z\tau$. Enters $p_{\rm flag}$.

\emph{B3, $Z$ on an inactive site (harmless).} The site is empty in every
branch, so $Z_i=+1$, $\mathcal A\propto I$, and nothing happens.

\emph{B4, $Z$ with hops: hop, kick, hop back (silent, subleading).}
Because of A1, the codeword at the moment of the kick is not a bare
configuration. It carries a small admixture of hopped configurations, with
amplitude $\sim\sqrt{\ell}$, where $\ell\le\ell_{\max}$ is the leakage of
Eq.~\eqref{eq:ell_def}. The hops are $J_x$ flip-flops in $H$, not noise:
they move an excitation without changing $\hat N$, and they are virtual,
off-resonant by $\Delta E\sim J_z$. An $X$ kick still changes $\hat N$ and
is flagged in full. A $Z$ kick on an active site is flagged on the bare
part, as in B2. On the admixture, however, the excitation can hop back
into the codespace before the end of the round, with a second amplitude
$\sim\sqrt\ell$. So $\mathcal A$ is no longer exactly zero: its entries
are of order $\sqrt\ell\cdot\sqrt\ell=\ell$, and
Eq.~\eqref{eq:per_history} gives a silent error of order $\ell^2$. This
enters $\varepsilon$ at order $4K\gamma_z\tau\,\ell_{\max}^2$, which is the
A3 error times a further factor $\gamma_z\tau$, and is subleading.

\medskip
\noindent\textbf{C. Two kicks.}
\begin{table*}[htpb!]
\centering
\small
\setlength{\tabcolsep}{5pt}
\begin{tabular}{lllll}
\hline\hline
 & Kicks & Probability & Outcome & Enters \\
\hline
C1 & $Z,Z$ on two active pairs, one in $\Delta$ & $16x(K-x)(\gamma_z\tau)^2$ & logical $Z$ & $\varepsilon$ \\
C2 & Other $Z,Z$ & -- & global sign, or reduces to B & -- \\
C3 & $X,X$ on the same site & $\tfrac12(\gamma_x+\gamma_y)^2\tau^2$ per site & random signs; $\tfrac12$ flagged ($\mathcal R$) & $\varepsilon\simeq\tfrac N8(\gamma_x+\gamma_y)^2\tau^2$ \\
C4 & $X,X$ on different sites & -- & flagged ($\hat N$, $t_p$, $\hat s_p\hat s_q$) & $p_{\rm flag}$ \\
C5 & $X,Z$ in either order & -- & flagged ($\hat N$) & $p_{\rm flag}$ \\
\hline\hline
\end{tabular}
\caption{Two kicks during a storage round, to leading order in
$\gamma_\mu\tau$. $X$ stands for either flip, $X$ or $Y$. C2 covers two
$Z$'s on the same site or the same pair, on two pairs both in or both
outside $\Delta=S\triangle S'$, or with at least one on an inactive site.
In C3 the site may be active or inactive.}
\label{tab:budget_two_kicks}
\end{table*}
As in B, $X$ stands for either flip. Two kicks on given sites $i\neq j$
occur, in either order, with probability $\gamma_{k_i}\gamma_{k_j}\tau^2$.
Two $X$ kicks on the same site occur with probability
$\tfrac12(\gamma_x+\gamma_y)^2\tau^2$, the factor $\tfrac12$ coming from
the ordering $t_1<t_2$. Every pair of kicks falls into one of five cases:
\begin{itemize}
\item $Z,Z$: a logical $Z$ if the two pairs straddle $\Delta$ (C1), and
harmless otherwise (C2);
\item $X,X$ on the same site: silent (C3);
\item $X,X$ on different sites: flagged (C4);
\item $X,Z$ in either order: flagged (C5).
\end{itemize}

\emph{C1, $Z,Z$ on two active pairs, one in $\Delta$ (silent).} Each
active pair holds one excitation, $\hat s_p=\pm1$ records which side it is
on, and $\Delta=S\triangle S'$ is the set of pairs on which the two
codewords disagree. A $Z$ on a site of pair $p$ acts as $\pm\hat s_p$
(Lemma~\ref{lemma:z-action}). On its own it is flagged (B2), because
reflection flips the sign of $\hat s_p$. Two $Z$'s on pairs $p\neq q$ act
as $\pm\hat s_p\hat s_q$. Reflection flips both signs, so the product
takes the same value on $|S\rangle$ and $|S^c\rangle$: the state stays
reflection-even and passes every check. Now compare the two codewords. If
$p\in\Delta$, $\hat s_p$ takes opposite values on $|S\rangle$ and
$|S'\rangle$; if $p\notin\Delta$, it takes the same value. So if exactly
one of $p,q$ lies in $\Delta$, the product gives $|0_L\rangle$ and
$|1_L\rangle$ opposite signs. Then $\mathcal A=\pm Z_L$, and
$\varepsilon_h=1$ by Eq.~\eqref{eq:diag_eps}: two $Z$ kicks suffice for a
logical error that passes every check.
Counting: $\Delta$ contains $2(K-x)$ active pairs and the other $2x$ lie
outside it. Choosing one of each gives $2(K-x)\cdot2x$ choices of
$(p,q)$, and each pair offers two sites, a further factor $4$. This gives
$16x(K-x)$ patterns, each with probability $(\gamma_z\tau)^2$. Enters
$\varepsilon$.

\emph{C2, other $Z,Z$ (harmless).} Two $Z$'s on the same site give
$Z^2=I$. On the two sites of one active pair they give
$Z_{p_L}Z_{p_R}=-1$, because the pair holds exactly one excitation: a
global sign. On two pairs both in $\Delta$, or both outside it, they give
$\pm\hat s_p\hat s_q$ with the same value on both codewords, again a
global sign. In all these cases $\mathcal A\propto I$. A $Z$ on an
inactive site acts as $+1$, which reduces the history to B2 or B3. No
effect beyond B.

\emph{C3, $X,X$ on the same site (silent).} Site $i$ is flipped at $t_1$
and flipped back at $t_2$. The configuration is restored, and nothing is
checked in between, so the excitation-number and pair checks pass. While
the site is flipped, however, each branch of a codeword sits at a
different energy. Let $\eta_S$ be the energy cost of flipping site $i$ in
configuration $S$, set by the Ising couplings to its neighbors, and
similarly $\eta_{S^c}$. During $\Delta t=t_2-t_1$ the two branches of
$|0_L\rangle$ therefore pick up different phases
\begin{equation}
\frac{|S\rangle+|S^c\rangle}{\sqrt2}\;\to\;
\frac{e^{-i\eta_S\Delta t}|S\rangle+e^{-i\eta_{S^c}\Delta t}|S^c\rangle}{\sqrt2},
\end{equation}
with relative phase $\theta_S=(\eta_S-\eta_{S^c})\Delta t$. The
reflection-even part of this state passes, with amplitude
$c_S=\cos(\theta_S/2)$ up to a phase; the reflection-odd part is flagged
by $\mathcal R$. The same happens to $|1_L\rangle$ with amplitude
$c_{S'}=\cos(\theta_{S'}/2)$, so
\begin{equation}
\mathcal A=\mathrm{diag}\big(c_S,\;e^{i\phi}c_{S'}\big),
\end{equation}
where $\phi$ is the leftover relative phase between the codewords. (If the
two flips differ, $X$ then $Y$ or the reverse, the residual
$Z_i=\pm\hat s_p$ on an active site turns $\cos$ into $\sin$; on an
inactive site $Z_i=+1$ changes nothing.) Eqs.~\eqref{eq:per_history} and
\eqref{eq:diag_eps} give
\begin{equation}
p_{\rm acc}=\tfrac12\big(c_S^2+c_{S'}^2\big),\qquad
\varepsilon_{\rm C3}=\tfrac14\big|c_S-e^{i\phi}c_{S'}\big|^2 .
\label{eq:flipback}
\end{equation}
The flip costs are of order $J_z$, and $\theta_S\neq\theta_{S'}$ because
the two codewords occupy different sites. For $J_z\tau\gg1$, averaging
over the kick times makes $\theta_S$ and $\theta_{S'}$ independent and
uniformly distributed, so $\overline{c^2}=\tfrac12$ and $\overline c=0$.
The acceptance then averages to $\tfrac12$ and the silent error to
$\tfrac14$, \emph{whatever} $\phi$ is. The error comes from the
independent random signs of $c_S$ and $c_{S'}$: the two codewords return
with unrelated signs, which is a logical $Z$. This holds on inactive sites
too. No excitation moves; the phases come from the density interactions,
so confinement does not suppress them. Summing $\tfrac14$ of
$\tfrac12(\gamma_x+\gamma_y)^2\tau^2$ over all $N$ sites gives
$\tfrac N8(\gamma_x+\gamma_y)^2\tau^2$. Sites near the center, where the
flip costs are smallest, randomize least, so this is an upper estimate. This channel is a cost of the always-on Hamiltonian: for $H=0$ the flipped
site acquires no branch-dependent phase, $c_S=c_{S'}=1$, and the
flip-back is harmless. The other half of these histories is flagged by $\mathcal R$ and adds $\tfrac N4(\gamma_x+\gamma_y)^2\tau^2$ to $p_{\rm flag}$, which is negligible next to B1. Enters $\varepsilon$.

\emph{C4, $X,X$ on different sites (flagged).} If both flips raise $b$, or
both lower it, on some branch, $\hat N$ changes by two. Otherwise the
excitation number is kept, but the flips either change the totals $t_p$
of the pairs involved or, if they hit the two sites of one active pair,
move that pair's excitation to the other side. That flips the sign of
$\hat s_p$ and violates every product check $\hat s_p\hat s_q$ containing
$p$. Either way $\mathcal A=0$. Enters $p_{\rm flag}$.

\emph{C5, $X,Z$ in either order (flagged).} The single flip changes
$\hat N$, as in B1, and the $Z$ cannot undo it, so $\mathcal A=0$. Enters
$p_{\rm flag}$.

\medskip
\noindent\textbf{D. Three or more kicks, and collective dephasing.}
\begin{table*}[htpb!]
\centering
\small
\setlength{\tabcolsep}{5pt}
\begin{tabular}{lllll}
\hline\hline
 & Kicks & Probability & Outcome & Enters \\
\hline
D1 & Odd number of $X$ & $\mathcal O((\Gamma\tau)^3)$ & flagged ($\hat N$) & $p_{\rm flag}$ \\
D2 & $Z$ on three active pairs & $\mathcal O((\gamma_z\tau)^3)$ & flagged ($\mathcal R$) & $p_{\rm flag}$ \\
D3 & A case of C plus a harmless kick & $\mathcal O((\Gamma\tau)^3)$ & as C & $\varepsilon$, subleading \\
D4 & $X$ on both sites of every pair in $\Delta$, or outside it & $\mathcal O((\gamma_{x,y}\tau)^{4\min(x,K-x)})$ & logical $X$ & $\varepsilon$, subleading \\
E & Collective dephasing & any & no effect & -- \\
\hline\hline
\end{tabular}
\caption{Three or more kicks, and collective dephasing. $X$ stands for
either flip. All histories with three or more kicks have total probability
at most $(\Gamma\tau)^3/6$.}
\label{tab:budget_higher}
\end{table*}
All histories with three or more kicks have total probability at most
$(\Gamma\tau)^3/6$. They fall into four cases:
\begin{itemize}
\item an odd number of $X$ kicks: flagged (D1);
\item $Z$'s on three different active pairs: flagged (D2);
\item a two-kick case of C plus a harmless kick: as C, at higher order
(D3);
\item $X$ kicks that carry one codeword into the other: silent, but of
order four or more (D4).
\end{itemize}

\emph{D1, odd number of $X$ kicks (flagged).} The excitation number
changes, and $\hat N$ catches it.

\emph{D2, $Z$ on three active pairs (flagged).} Three $Z$'s on three
different active pairs act on an odd number of pairs and leave the state
reflection odd (Theorem~\ref{thm:z-preserve}), so $\mathcal R$ catches
them.

\emph{D3, a two-kick case plus a harmless kick.} The remaining three-kick
histories are a case of C plus a harmless kick, a $Z$ on an inactive site
or a second $Z$ on an already kicked pair. They reproduce C at higher
order.

\emph{D4, $X$ kicks from one codeword to the other (silent, subleading).}
Flipping both sites of an active pair moves its excitation to the other
side. Doing this on every pair of $\Delta$ carries $|S\rangle$ into
$|S'\rangle$, which takes $4(K-x)$ kicks, and doing it on every active
pair outside $\Delta$ carries $|S\rangle$ into $|S'^c\rangle$, which takes
$4x$ kicks. Either way $\mathcal A=X_L$. The shortest such history has
$4\min(x,K-x)\ge4$ kicks and probability of order
$(\gamma_{x,y}\tau)^{4\min(x,K-x)}$.

\medskip
\noindent\textbf{Collecting terms.}
At first order in $\gamma\tau$ nothing is silent. The flagged probability
is B1 + B2, plus the leakage at the end of the round, A1 + A2, which
together make up $\bar\ell(\tau)$. This is Eq.~\eqref{eqSI:pflag}. A5 is
excluded by the assumption $g_N\tau\ll1$, and the second-order flagged
parts of C3 and C4 are negligible. The silent error first appears at
second order, from C1 and C3, which give the first two terms of
Eq.~\eqref{eqSI:eps}. To these we add the coherent silent errors A3 and
A4, which make up $\varepsilon_{\rm coh}$.
\end{proof}

\medskip
\noindent\textbf{Remark 1 (the logical phase).}\label{eq:remark1}
The two codewords have different energies: their Ising energies differ by $\delta=E(S')-E(S)\propto J_z$, and hopping shifts each by a slightly different amount at second order. A superposition of them therefore precesses at a deterministic frequency. This precession is part of the target evolution $U_L(\tau)$ and is removed in software by a virtual $Z$ rotation at readout, with no operation on the chain during storage. It requires the logical frequency to be calibrated, and slow drifts of $J_z$ between rounds to be tracked or refocused by a logical echo~\cite{Hahn1950,ViolaLloyd1998}. Since A4 requires only $|\delta|\gg g_d$, with $g_d\sim J_x^4/J_z^3$ for the minimal code, the logical pair can in principle be chosen with $E(S')\approx E(S)$, which largely removes this calibration requirement while keeping A4 negligible. The bare edge qubit has $\delta=0$ by mirror symmetry and needs no tracking.

\medskip
\noindent\textbf{Remark 2 (size dependence).}
At fixed couplings, the sector leakage decreases with $N$
[Eq.~\eqref{eq:sector_leakage}], while the spatial leakage approaches an
$N$-independent floor. The kick terms, by contrast, grow with $N$: the
flags from single flips as $N(\gamma_x+\gamma_y)\tau$ (B1), and the silent
error from flip-backs as $\tfrac N8(\gamma_x+\gamma_y)^2\tau^2$ (C3),
because every spin of the chain, active or not, can be kicked. A longer
chain therefore needs shorter rounds, $N\gamma\tau\ll1$, at fixed
acceptance; increasing $N$ does not by itself lengthen the useful storage
time. This does not conflict with the size scaling of Eq.~\eqref{eq:sector_leakage}, which concerns the
coherent leakage generated by $H$: that is the part of the error that a
Hamiltonian can suppress, and it is the part that improves with $N$. The
growth of the kick terms is the generic cost of coupling more physical
qubits to the environment, shared by every encoded memory, and is handled
here by the checks rather than by the Hamiltonian.

\subsection{Baseline: the unencoded edge qubit}
\label{sec:bare_qubit}

To isolate what the encoding contributes, consider a single excitation on either edge, $|0_B\rangle=|1\rangle$, $|1_B\rangle=|N\rangle$, in the $b=1$ sector. This qubit has every protection except the encoding: collective dephasing acts trivially (Lemma~\ref{lem:kicks}), hopping is suppressed as $2(J_x/\delta V_1)^2$ [Eq.~\eqref{eq:edge_leakage}], and mirror tunneling is exponentially small in $N$ (Sec.~\ref{sec:SpatialConfinement_SI}).

Local dephasing, however, is a weight-one logical error. Since $Z_i=1-2\hat n_i$, on the qubit subspace $Z_1=Z_B$ and $Z_N=-Z_B$. No check can detect it, since distinguishing $Z_1|\psi\rangle$ from $|\psi\rangle$ would require measuring the qubit; so $d_Z=1$. Flips and hops can be flagged through $\hat N$ and $\hat n_1+\hat n_N$, and dephasing on empty sites acts as $+1$, but an odd number of kicks on the two edge sites gives, by Lemma~\ref{lem:kicks}
\begin{equation}
\varepsilon_B=\tfrac12\big(1-e^{-4\gamma_z\tau}\big)\simeq2\gamma_z\tau,
\label{eq:eps_bare}
\end{equation}
first order however strong the confinement. The code converts this into the flagged term $4K\gamma_z\tau$ of Eq.~\eqref{eqSI:pflag}.

For $\gamma_x\tau=\gamma_y\tau=\gamma_z\tau=10^{-3}$, $N=20$, $K=2$, $x=1$, $\alpha=0.4$ and $J_z/J_x=100$, Eq.~\eqref{eq:eps_bare} gives $\varepsilon_B=2.0\times10^{-3}$. Evaluating Eq.~\eqref{eqSI:eps} term by term
\begin{equation}
\varepsilon=\underbrace{1.6\times10^{-5}}_{16x(K-x)(\gamma_z\tau)^2}
+\underbrace{1.0\times10^{-5}}_{\frac N8(\gamma_x+\gamma_y)^2\tau^2}
+\varepsilon_{\rm coh},\qquad
\varepsilon_{\rm coh}\lesssim\langle P_{\rm leak}\rangle^2\approx1.1\times10^{-5}.
\label{eq:eps_numbers}
\end{equation}
Here $\langle P_{\rm leak}\rangle=P^{\rm spatial}_{\rm leak}+P^{\rm sector}_{\rm leak}\approx3.3\times10^{-3}$, with $P^{\rm spatial}_{\rm leak}=3.3\times10^{-3}$ from exact diagonalization [Fig.~\ref{Fig1}(d)] and $P^{\rm sector}_{\rm leak}\approx6\times10^{-6}$ from summing Eq.~\eqref{eq:TLS_leakage} over all $B_x$ and pair-creation channels of the two codewords at $B_x/J_x=0.1$; the logical frequency is assumed to be tracked (Remark~1). Thus $\varepsilon\lesssim3.7\times10^{-5}$, compared with $\varepsilon_B=2.0\times10^{-3}$ for the bare edge qubit [Eq.~\eqref{eq:eps_bare}]: a reduction of the silent error by a factor of about $\varepsilon_B/\varepsilon\approx54$. Evaluating Eq.~\eqref{eqSI:pflag} in the same way
\begin{equation}
p_{\rm flag}=\underbrace{0.040}_{N(\gamma_x+\gamma_y)\tau}
+\underbrace{0.008}_{4K\gamma_z\tau}
+\underbrace{0.003}_{\bar\ell(\tau)}
\simeq0.051,
\label{eq:pflag_numbers}
\end{equation}
where $\bar\ell(\tau)\approx\langle P_{\rm leak}\rangle=3.3\times10^{-3}$. About $5\%$ of rounds are thus discarded.

\section{Robustness to Unitary Experimental Imperfections}
\label{sec:unitary errors}
\subsection{Static Hamiltonian disorder}

Real devices have static imperfections from fabrication, calibration, and inhomogeneous fields. We add random static fluctuations to every coupling
\begin{align}
H &= \sum_{i<j} \frac{J_z + \delta J_{ij}}{|i-j|^\alpha} \sigma_i^z \sigma_j^z
+ \sum_i (B_x + \delta B_i) \sigma_i^x + \sum_i (J_x + \delta J^x_i) \sigma_i^x \sigma_{i+1}^x,
\end{align}
and ask what each protection requires.

\textit{Sector confinement.} Disorder in $J_z$ broadens each sector into a band of width $\Gamma_{\rm dis}$, but the sectors remain off-resonant as long as $\Gamma_{\rm dis}\ll\Delta_{b,b'}$. Since the gaps grow as $J_zN^{1-\alpha}$ while $\Gamma_{\rm dis}$ is set by the disorder strength, this condition becomes easier to satisfy as the chain grows, and the leakage of Eq.~\eqref{eq:sector_leakage} is only renormalized.

\textit{Spatial confinement.} Disorder in $J_z$ shifts the potential by $\delta V(i)$, and disorder in $J_x$ changes the hopping. Hops stay off-resonant as long as
\begin{equation}
|J_x+\delta J^x_i|,\ |\delta V(i+1)-\delta V(i)|\ \ll\ |\Delta_i| ,
\end{equation}
in which case Eq.~\eqref{eq:spatial_leak_general} holds with renormalized gaps. Disorder deforms the confining well but does not remove it, and since $|\Delta_i|\propto J_z$, increasing $J_z$ restores the hierarchy against disorder in $J_x$ and $B_x$.

\textit{The code.} The mirror active-pair code needs one more condition, because it relies on reflection symmetry. Disorder in the pairwise couplings splits the two branches of each codeword by
\begin{equation}
\varepsilon_S=E(S)-E(S^c)=\mathcal O(\delta J),
\end{equation}
so $|v_S\rangle$ rotates toward the reflection-odd state at rate $\varepsilon_S$, and the $\mathcal R$ check flags otherwise clean rounds with probability $\simeq(\varepsilon_S\tau/2)^2$. The code therefore requires $|\varepsilon_S|\tau\ll1$. Unlike the confinement conditions, this one is not relaxed by increasing $J_z$ if the disorder is a fixed fraction of $J_z$.

\subsection{Imperfect state preparation}
\label{sec:state_prep}

A realistic preparation produces the target codeword $|\psi_0\rangle\in\mathcal C$ plus a small error
\begin{equation}
|\tilde\psi_0\rangle=\sqrt{1-\eta^2}\,|\psi_0\rangle+\eta\,|\delta\psi\rangle,
\qquad \langle\psi_0|\delta\psi\rangle=0,\quad \eta\ll1 .
\end{equation}
With $U=e^{-iH\tau}$ and the intended evolution $|\psi_\tau\rangle=U_L(\tau)|\psi_0\rangle$ (Sec.~\ref{sec:memory_SI}), the fidelity without checks is
\begin{equation}
F=(1-\eta^2)|A|^2+\eta^2|B|^2+2\eta\sqrt{1-\eta^2}\,\mathrm{Re}(A^*B),
\end{equation}
where
\begin{equation}
A=\langle\psi_\tau|U|\psi_0\rangle,\qquad B=\langle\psi_\tau|U|\delta\psi\rangle .
\end{equation}
The cross term makes the infidelity first order in $\eta$.

\textit{Heralding.} The end-of-round checks remove this term. Let $P$ be the projector onto the codespace, as in Sec.~\ref{sec:memory_SI}; it is contained in, and distinct from, the sector projector $P_b$. The accepted state is proportional to
\begin{equation}
\sqrt{1-\eta^2}\,PU|\psi_0\rangle+\eta\,PU|\delta\psi\rangle .
\end{equation}
The first term is the ideal evolution. Only the part of the second term orthogonal to it causes an error, so
\begin{equation}
1-F_{\rm acc}\lesssim\eta^2\,\big\|PU|\delta\psi\rangle\big\|^2 .
\label{eq:prep_accepted}
\end{equation}
The error is flagged with probability $\simeq\eta^2$, and the accepted infidelity is set by how much of $|\delta\psi\rangle$ the Hamiltonian carries into $\mathcal C$. Confinement controls this amount, as we now show for each type of error.

\textit{Sector-mixing errors.} A misapplied pulse leaves weight in another sector, $|\delta\psi\rangle\in\mathcal H_{b'}$ with $b'\neq b$. This weight returns to $\mathcal H_b$ only through $V_\perp$, across the gap $\Delta_{b,b'}$. This is sector leakage in reverse, so by Eq.~\eqref{eq:TLS_leakage}
\begin{equation}
\overline{\big\|PU|\delta\psi\rangle\big\|^2}\lesssim P^{\rm sector}_{\rm leak},
\end{equation}
with $P^{\rm sector}_{\rm leak}$ from Eq.~\eqref{eq:sector_leakage}. The error is flagged by $\hat N$, and the accepted infidelity is $\mathcal O(\eta^2P^{\rm sector}_{\rm leak})$, which vanishes as $N\to\infty$ for $\alpha<1/2$.

\textit{Errors within the sector.} If $|\delta\psi\rangle$ is reflection odd, it stays reflection odd, since $[H,\mathcal R]=0$ for mirror-symmetric couplings. It never enters $\mathcal C$, and its accepted infidelity vanishes; static disorder relaxes this as described in Sec.~\ref{sec:unitary errors}. If $|\delta\psi\rangle$ is reflection even but violates a pair total or a product check, it can reach $\mathcal C$ only through $r\ge1$ hops, each across an off-resonant gap [Eq.~\eqref{eq:hop_gap}]. Its accepted infidelity is then $\mathcal O\big(\eta^2(J_x/J_z)^{2r}\big)$.

\textit{Logical errors.} If $|\delta\psi\rangle\in\mathcal C$, the wrong logical state was prepared. It passes every check and lowers the fidelity by $\eta^2$, a floor shared by any code.

\end{document}